\documentclass[fleqn,usenatbib]{mnras}

\usepackage{newtxtext,newtxmath}

\usepackage[T1]{fontenc}

\DeclareRobustCommand{\VAN}[3]{#2}
\let\VANthebibliography\thebibliography
\def\thebibliography{\DeclareRobustCommand{\VAN}[3]{##3}\VANthebibliography}

\usepackage{graphicx}	
\usepackage{amsmath}	
\usepackage{enumitem}

\newcommand{\Omegab}{\Omega_\mathrm{b}}
\newcommand{\phib}{\phi_\mathrm{b}}

\newcommand{\thetas}{\theta_\mathrm{s}}
\newcommand{\Omegares}{\Omega_\mathrm{res}}

\newcommand{\vcsun}{v_\mathrm{c}(R_0)}
\newcommand{\vcout}{v_\mathrm{c}(20\,\mathrm{kpc})}

\newcommand{\kmskpc}{\mathrm{km}\,\mathrm{s}^{-1}\,\mathrm{kpc}^{-1}}
\newcommand{\kpckms}{\mathrm{kpc}\,\mathrm{km}\,\mathrm{s}^{-1}}
\definecolor{outred}{HTML}{b2182b}
\definecolor{inblue}{HTML}{2166ac}

\title[Bar resonances in \textit{Gaia} DR4]{Tuning the Milky Way with bar resonances in \textit{Gaia} DR4}

\author[A. M. Dillamore et al.]{
Adam M. Dillamore,$^{1}$\thanks{E-mail: a.dillamore@surrey.ac.uk (AMD)} Elliot Y. Davies,$^{2}$ and Jason A. S. Hunt$^{1}$
\\
$^{1}$School of Mathematics and Physics, University of Surrey, Guildford GU2 7XH, UK\\
$^{2}$MIT Kavli Institute For Astrophysics and Space Research, 70 Vassar St, Cambridge, MA 02139, USA
}

\date{Accepted XXX. Received YYY; in original form ZZZ}

\pubyear{\the\year{}}

\begin{document}
\label{firstpage}
\pagerange{\pageref{firstpage}--\pageref{lastpage}}
\maketitle

\begin{abstract}
Resonances of the Milky Way's bar trap stars and create overdensities in the phase space of both the disc and the stellar halo. We use a novel method to locate these features in data from \textit{Gaia} DR4, and use them to constrain the Galactic potential and pattern speed of the bar. This method works by locating the regions of frequency space where the bar has created non-uniform distributions in angle space. We apply the method to simulated mock data and find that it is able to recover the pattern speed to within $\sim0.5\,\kmskpc$. We fit our model to a series of resonances detected in the Milky Way halo, which are present across a wide range of metallicities (from [M/H]~$<-2$ to [M/H]~$>0$). We infer that the bar's pattern speed is $\Omegab=30.4_{-1.1}^{+1.2}\,\kmskpc$, and the Milky Way's mass enclosed within a radius of 20 kpc is $M(<20\,\mathrm{kpc})=(2.06\pm0.07)\times10^{11}\mathrm{M}_\odot$. While the inferred potential is broadly consistent with accepted Milky Way models, the pattern speed is lower than a large majority of recent estimates.
\end{abstract}



\section{Introduction}
The Galactic bar is one of the major components of the Milky Way, accounting for about a third of its stellar mass \citep{bland-hawthorn2016} and dominating the inner potential. It rotates with a pattern speed (angular frequency) $\Omegab$, which may be decreasing with time due to dynamical friction with the dark matter halo \citep{Deb98,chiba2021,zhang25,archer2026}. Despite being a fundamental property of our Galaxy, the pattern speed remains poorly constrained, with most recent estimates ranging from $\Omegab\approx30-45\,\kmskpc$ \citep[see][for a review]{huntvasiliev}. The bar is estimated to have formed $\sim8-10$~Gyr ago \citep[e.g.][]{bovy2019,sanders2024,haywood2024}, and may have been triggered by the merger of the Milky Way with \textit{Gaia} Sausage-Enceladus \citep[GSE;][]{belokurov2018,helmi2018}, as suggested by \citet{merrow2024}.

The bar interacts with the rest of the Galaxy via its \textit{resonances}. These are regions of phase space where the orbital frequencies are commensurate (i.e. in integer ratio) with the bar's pattern speed. In this paper we consider resonances of the form
\begin{equation}
    l\Omega_r+m(\Omega_\phi-\Omegab)=0,
\end{equation}
where $\Omega_i$ are orbital frequencies and $(l,m)$ is a set of integers. For example, the corotation (CR) and outer Lindblad (OLR) resonances have $(l,m)=(0,2)$ and $(1,2)$ respectively. Resonances can trap orbits, creating detectable overdensities in phase space. Moving groups in the disc such as the Hercules and Sirius streams have long been associated with bar or spiral arm resonances \citep[e.g.][]{dehnen2000,Pe17,monari19,Huntbovy2018,hunt2018,hunt2019,binney2020,chiba2021_treering,trick2021,trick2022,wheeler2022,huntvasiliev}. Modelling the orbits of stars in these overdensities is a key method used to constrain properties of the bar. For instance, the Hercules stream has been associated with either the CR or the OLR, and used to constrain both the bar's pattern speed \citep{dehnen2000,binney2020,chiba2021_treering} and its deceleration rate \citep{chiba2021}.

The bar's resonances also create substructure in the stellar halo \citep{moreno2015,dillamore2023,dillamore2024,dillamore2025,tomlinson2026,gherghinescu2026,archer2026}. These appear as overdense regions of net radial motion in energy-angular momentum $(L_z,E)$ space. At low angular momentum ($L_z\lesssim500\,\mathrm{kpc}\,\mathrm{km}\,\mathrm{s}^{-1}$) they form `streams' (i.e. moving groups) of stars in radial phase space $(r,v_r)$, analogous to those in the disc. These were initially thought to result from the phase mixing of debris from the GSE \citep{belokurov_chevrons}, but \citet{dillamore2024,dillamore2025} showed that their asymmetry in $v_r$ is better explained by trapping in the bar's CR and OLR resonances. They pass through the solar neighbourhood on inward-moving orbits ($v_r<0$).

Two recent studies have discussed overdensities in $(r,v_r)$ space using \textit{Gaia} DR4 data \citep{gaiadr4}. \citet{zhu2026} argue that the `chevrons' discovered by \citet{belokurov_chevrons} are a combination of bar resonances and phase-mixed debris from the GSE. \citet{nibauer2026} have reported the discovery of a set of shells in the halo, with apocentres of $\approx13$~kpc and $\approx23$~kpc. These are not the same structures as the chevrons of \citet{belokurov_chevrons}; they have different apocentres, are symmetric in $v_r$, and have broader energy distributions. They also have a favoured metallicity consistent with the GSE, so are likely true remnants of that merger. The halo therefore contains a mix of shells formed by accretion events and bar resonances.

We previously used the halo resonances to constrain the bar's pattern speed and the Galaxy's rotation curve using data from \textit{Gaia} DR3 \citep{dillamore2025}. In this paper we aim to do the same with newly released data from DR4, which has significantly more precise measurements of stars' positions and velocities \citep{gaiadr4,gaiadr4_rvs}. We have developed a novel method that uses all six dimensions of phase space to locate resonances based on the angle and frequency distributions of stars. This is an improvement on previous methods, and is not affected by spatial selection functions. Angle space has previously been used to constrain resonances in the disc by \citet{trick2022}.

The dynamics of a particle near resonance is best described using the slow angle,
\begin{equation}
    \thetas\equiv l\theta_r+m(\theta_\phi-\phib),
\end{equation}
where $\phib$ is the angle of the bar, and $\theta_i$ are the angle variables. In an unperturbed (axisymmetric) potential, these increase linearly in time at a rate equal to the frequencies, $\dot{\theta}_i=\Omega_i$. If the bar is a simple quadrupolar perturbation to the potential, $\thetas$ obeys the equation of a pendulum \citep[e.g.][]{chirikov1979,monari2017,chiba2021},
\begin{equation}
    \ddot{\theta}_\mathrm{s}\propto\mathrm{sin}\,\thetas.
\end{equation}
The slow angle of a resonantly trapped star \emph{librates} about a certain value instead of circulating through a range of $2\pi$. This means that a resonant stellar population will be composed of stars with a non-uniform distribution of $\thetas$. At a fixed position this corresponds to an asymmetric distribution of $v_r$. This is the cause of the net radial streaming motion seen in the disc and halo moving groups. By contrast, a phase-mixed population unaffected by resonances is uniformly distributed in angle space. Our approach is to locate resonances based on which regions of frequency space have non-uniform $\thetas$ distributions. This enables us to infer the pattern speed $\Omegab$. Repeating with different resonances also allows us to constrain the potential, since each resonance must return the same value of $\Omegab$. If our model of the Milky Way is seen as a musical instrument, this method is equivalent to tuning its strings until each plays in harmony.

The rest of this paper is arranged as follows. In Section~\ref{section:data} we briefly describe our simulated and observational (\textit{Gaia} DR4) data. Section~\ref{section:signatures} identifies signatures of bar resonances in the data, and compares them with predictions from the simulation. In Section~\ref{section:method} we explain our method for locating resonances and constraining the potential and pattern speed, including demonstrations with the mock simulated data. Section~\ref{section:results} presents the constraints from applying the method to \textit{Gaia} DR4 data, and we summarise our conclusions in Section~\ref{section:conclusions}.

\section{Data}\label{section:data}
We use our method on two sets of data. We first test it on mock data generated from different snapshots of a test particle simulation. We then apply it to observational data from \textit{Gaia} DR4. We work in a left-handed coordinate system where the Milky Way's disc has positive total angular momentum $L_z$. We assume that the Sun lies in the Galactic plane at a distance $R_0=8.277$~kpc from the Galactic centre \citep{gravity2021,gravity2022}, moving with velocity $(v_R,v_\phi,v_z)=(-11.1,251.5,7.25)\,\mathrm{km}\,\mathrm{s}^{-1}$ \citep{schonrich2010,gravity2021,gravity2022,reid2020}. In the simulation we place the Sun at an angle of $\phi_\odot=-30^\circ$ relative to the bar's major axis \citep{wegg2015}, although this does not affect our fitting method. The two sets of data are described in turn below.

\subsection{Simulation}
We generate mock data from a test particle simulation of a stellar halo interacting with a Milky Way-like bar. This is run in \textsc{Agama} \citep{agama}, and is similar to those described by \citet{archer2026}. We use a modified \citet{hunter2024} barred potential, where the bar grows in amplitude before its pattern speed starts decreasing. The deceleration rate increases from zero to a steady $\eta\equiv-\dot{\Omega}_\mathrm{b}/\Omegab^2=0.003$, consistent with estimates for the Milky Way \citep{chiba2021,zhang25,archer2026}.  The pattern speed decreases from $\Omegab=60\,\kmskpc$ to $\approx30\,\kmskpc$ at the final snapshot. The length of the bar grows roughly in proportion to the corotation radius.

The initial conditions of the simulated halo are taken from a Double Power Law distribution function (DF) in \textsc{Agama} \citep{agama}, with inner slope $\Gamma=1$, outer slope $\mathrm{B}=4$, and characteristic action $J_0=2000\,\mathrm{kpc}\,\mathrm{km}\,\mathrm{s}^{-1}$. To give a large number of stars on eccentric orbits close to the Galactic plane, we set the anisotropy and flattening coefficients to $h_r=g_r=0.3$ and $h_z=g_z=2$. This DF is sampled with $2\times10^7$ particles in the initial axisymmetric potential, which is the azimuthally averaged \citet{hunter2024} potential. We refer to this as our fiducial potential. To reduce computational expense we remove stars with very high energies ($E>-10^4\,\mathrm{km}^2\,\mathrm{s}^{-2}$), leaving 16,713,883 particles. Unless stated otherwise, we use the final snapshot of the simulation, which corresponds to a pattern speed of $\Omegab=30.15\,\kmskpc$.

In order to test our method on mock data with realistic errors, we add Gaussian errors to the distances, proper motions, and line-of-sight velocities of the simulated data. The distance error corresponds to a parallax uncertainty of $\sigma_\varpi=0.012$~mas, and the proper motion and line-of-sight velocity uncertainties are $\sigma_\mathrm{pm}=0.03$~mas\,yr$^{-1}$ and $\sigma_\mathrm{los}=2$~km\,s$^{-1}$ respectively.

\subsection{\textit{Gaia} DR4}
We select all stars from \textit{Gaia} DR4 \citep{gaiadr4} with reliable astrometry, finite radial velocity from the Radial Velocity Spectrometer \citep{gaiadr4_rvs}, parallax signal to noise $\varpi/\sigma_{\varpi}>10$, radial velocity error $\sigma_\mathrm{los}<10\,\mathrm{km}\,\mathrm{s}^{-1}$ and RUWE~$<1.4$. We calculate distances from inverse parallax using the tentative zero-point offset. We remove stars belonging to globular clusters in the \citet{vasiliev2021} catalogue, by excluding those lying less than two selection radii $r_\mathrm{max}$ from each cluster. This leaves us with a sample of 47,409,932 stars.

\subsection{Spatial cuts}
In both the data and simulation, we limit our sample to stars with a Galactocentric azimuth $\phi$ less than $20^\circ$ away from that of the Sun, Galactic latitude $|b|>10^\circ$, and distance $D<5\,\mathrm{kpc}$. In the simulation we utilise the symmetry of the Galaxy and also select stars in the equivalent volume on the opposite side of the Galactic centre. These cuts leave us with 336,661 particles in the simulation, and 23,646,389 stars in DR4.
\begin{figure*}
  \centering
  \includegraphics[width=\textwidth]{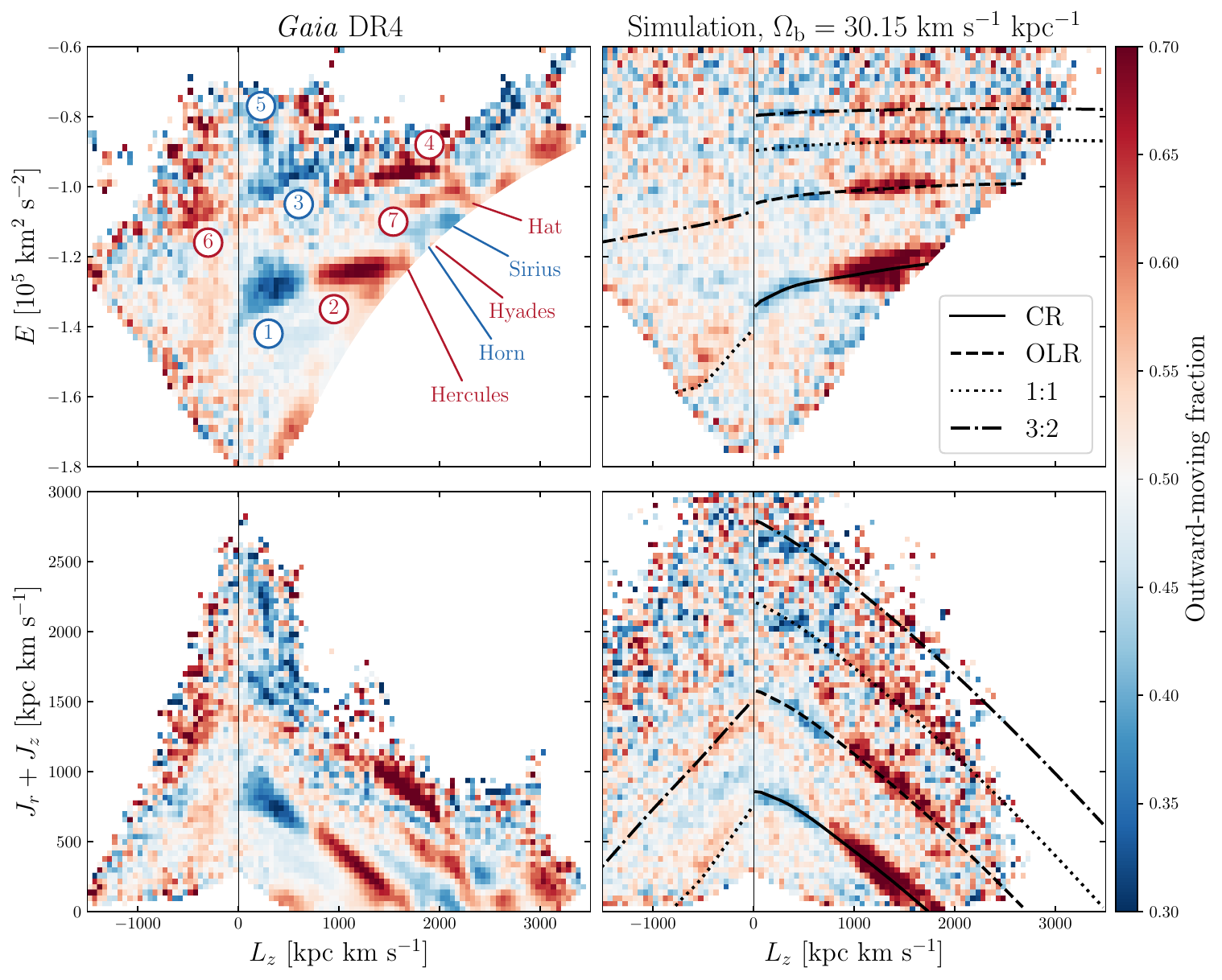}
  \caption{Integral of motion space in the Solar neighbourhood in \textit{Gaia} DR4 (left-hand column) and the simulation (right-hand column), coloured by fraction of stars with $v_R>0$. Both are calculated in the same potential. The top and bottom rows show energy-angular momentum space $(L_z,E)$ and action space $(L_z,J_r+J_z)$ respectively. In the simulation we show the loci of a series of resonances. In the \textit{Gaia} data we label known moving groups in the disc (e.g. Hercules stream), and assign numbers to the most prominent moving groups in the halo. Each is coloured according to whether it is inward (blue) or outward (red) moving.}
   \label{fig:IoM_space}
\end{figure*}
\begin{table*}
\caption{Summary of the most prominent moving groups in the halo. The centroids of the groups in $(L_z,E)$ space are given, with the energy quoted relative to the energy of a circular orbit at the Sun's radius. We assign resonances to each according to clear analogues in the simulation. We also list substructure which can be associated with parts of each group.}
\begin{center}
\begin{tabular}{ c|c|c|c|c|c }
 \hline
 Group & Radial direction & Centroid $L_z$ [kpc km s$^{-1}$] & Centroid $E-E_\mathrm{circ}(R_0)$ [$10^5$ km$^{2}$ s$^{-2}$] & Associated resonance & Associated substructure \\
 \hline
1 & \textcolor{inblue}{In} & 329 & $-0.113$ & CR & \\
2 & \textcolor{outred}{Out} & 1202 & $-0.066$  & CR & Hercules stream, `Shakti'\\
3 & \textcolor{inblue}{In} & 393 & 0.188 & OLR & \\
4 & \textcolor{outred}{Out} & 1652 & 0.222 & OLR \\
5 & \textcolor{inblue}{In} & 252 & 0.310 & 1:1 \\
6 & \textcolor{outred}{Out} & $-453$ & 0.110 & Retrograde 3:2 \\
7 & \textcolor{outred}{Out} & 2033 & 0.146 & Unknown & Hat \\
 \hline
\end{tabular}
\label{tab:moving_groups}
\end{center}
\end{table*}
\begin{figure*}
  \centering
  \includegraphics[width=\textwidth]{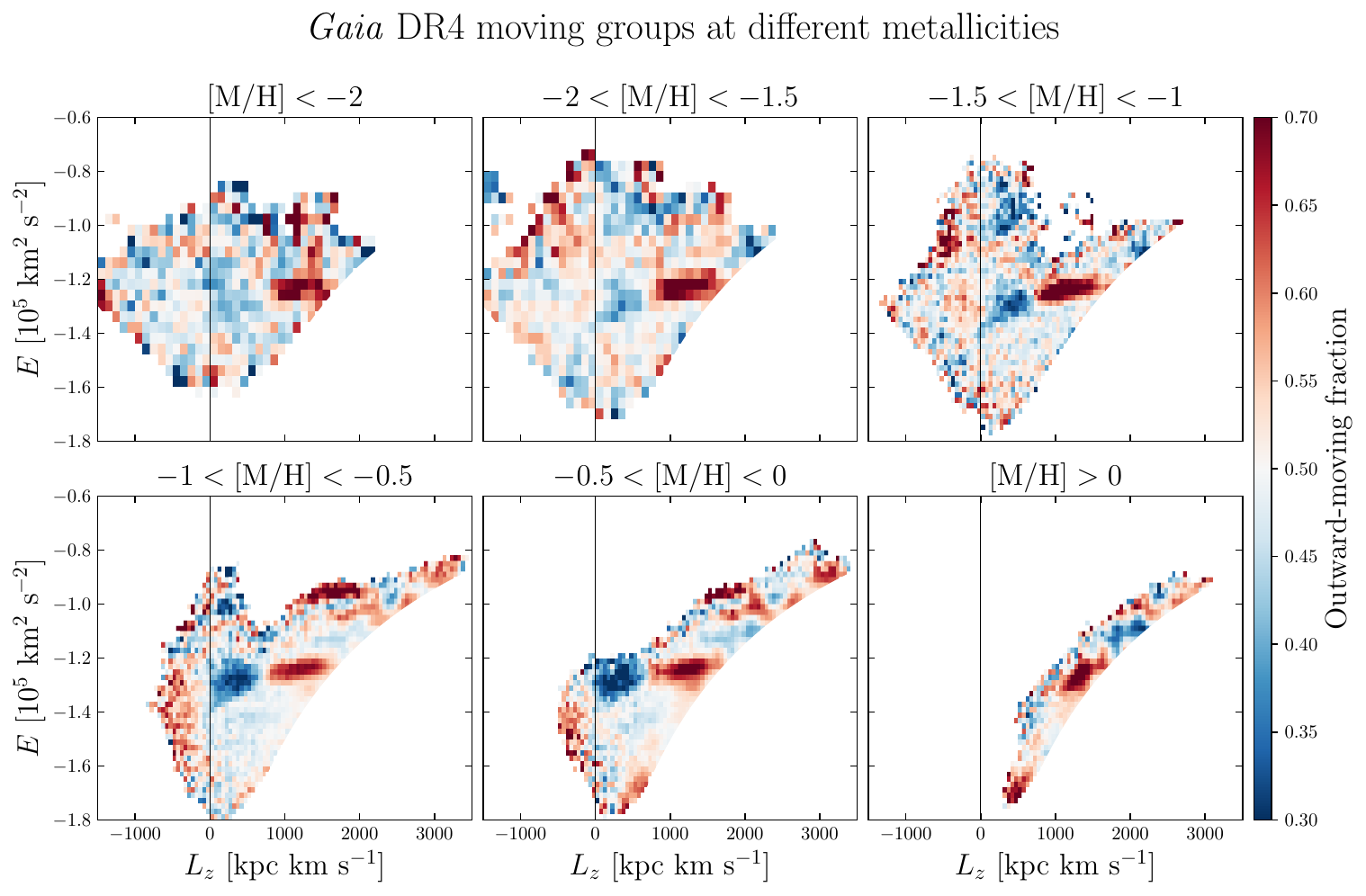}
  \caption{$(L_z,E)$ space coloured by $v_R>0$ fraction, split by metallicity bin. Metallicities [M/H] are derived from \textit{Gaia} DR4 XP spectra by \citet{ji2026}. The moving groups labelled in Fig.~\ref{fig:IoM_space} persist across a very wide range of metallicity, as expected for resonances.}
   \label{fig:IoM_space_metallicity}
\end{figure*}
\section{Signatures of halo resonances in \textit{Gaia} DR4}\label{section:signatures}
We first search for and identify resonant features in the phase space of the Milky Way. We use \textsc{Agama} for all dynamical calculations, here and elsewhere. In the top row of Fig.~\ref{fig:IoM_space} we show the energy vs. angular momentum space $(L_z,E)$ of the DR4 sample (left-hand panel) and the simulation sample (without artificial errors; right-hand panel). These quantities are all calculated in the azimuthally averaged \citet{hunter2024} potential. In order to reveal resonant features, the space is coloured by the fraction of stars in each pixel with cylindrical radial velocity $v_R>0$. Pixels with more stars moving outwards (inwards) are shown in red (blue). The bottom row of the same figure shows action space $(L_z,J_r+J_z)$. This projection is chosen because the features of interest appear more sharply than when plotting $J_r$ or $J_z$ individually against $L_z$.

In the simulation we show the loci of the major resonances with black lines. As explained by \citet{dillamore2024}, these coincide with a series of moving groups. On the prograde side ($L_z>0$), these have $v_R<0$ at low angular momentum ($L_z\lesssim800\,\kpckms$), and $v_R>0$ at high angular momentum ($L_z\gtrsim800\,\kpckms$). This pattern is predicted by theory in \citet{dillamore2024}. Weaker features with $v_R>0$ are also seen along the retrograde ($L_z<0$) 1:1 and 3:2 resonances.

Similar features are seen in the \textit{Gaia} DR4 data. We label the most prominent features in the halo with the numbers 1--7, and also indicate well-known moving groups in the local disc \citep[e.g.][]{dehnen2000,antoja2008,ramos2018,kushniruk2017}. We summarise the seven halo moving groups in Table~\ref{tab:moving_groups}, giving their radial directions and approximate $(L_z,E)$ locations. The energy is quoted relative to a circular orbit at the Sun's radius, so is approximately correct in other potential models.

Based on the simulation, we associate resonances with most of the moving groups. Groups 1 and 2 are clearly analogous to the CR features in the simulation, so this association is unambiguous (assuming that the bar has a pattern speed in the range $20-45\;\kmskpc$, as most studies now agree). Group 2 is connected to the Hercules stream in the disc, which is also likely to be due to trapping in the CR. An overdensity at the location of group 2 was previously associated with bar resonances by \citet{My18}. It is also the feature that \citet{malhan2024} named `Shakti' and claimed to be an accreted substructure. However, its strong radial motion and match to our simulation provide very clear evidence that it is due to resonant trapping.

Groups 3 and 4 are at higher energy, and are approximately continuous with each other. These can be matched with reasonable confidence to the OLR in the simulation, although we note that the shapes of these groups are more complicated in the data. Group 5 is the next low-$|L_z|$ inward-moving feature above group 3, so we associate this with the 1:1 resonance ($l=m=2$). This is also seen in the simulation, though the feature is stronger in the data. Group 6 is a retrograde outward-moving group which appears to be continuous with group 3. We therefore associate this with the retrograde 3:2 resonance ($l=3$, $m=2$). This is seen weakly in the simulation, most clearly in $(L_z, J_r+J_z)$ space (bottom-right panel).

Finally, there is a group that has no analogue in the simulation. Group 7 is outward-moving and lies just below group 4. It connects to the Hat moving group in the disc, which has previously been associated with the OLR \citep[e.g.][]{monari19,trick2021,kawata2021}. However, it has no inward-moving counterpart at $L_z\lesssim800\,\kpckms$, so does not resemble the OLR in the simulation. This feature therefore has no obvious association with any bar resonance, yet remains potentially explainable by spiral structure \citep[e.g.][]{hunt2017,hunt2018}. We defer further exploration of this feature to future work. There is also another unexplained outward-moving group, just below group 3 at small $L_z$. This is not predicted by the simulation, so does not have a simple bar-related explanation.

We note that groups 1 and 3 correspond to the inward-moving `chevrons' discovered in radial phase space $(r,v_r)$ by \citet{belokurov_chevrons}, and discussed by \citet{dillamore2024,dillamore2025} and \citet{zhu2026}. Our interpretation of their resonant origin (CR and OLR respectively) matches our previous conclusions in \citet{dillamore2024,dillamore2025}. 

\subsection{Metallicity dependence}
In addition to net radial motion, another distinguishing feature of resonances is their presence across a wide range of metallicities. This is because resonances are produced dynamically, so affect all stars at a given phase space location equally. This allows resonances to be distinguished from unmixed accreted structures, which have a much narrower range of metallicities.
\begin{figure*}
  \centering
  \includegraphics[width=\textwidth]{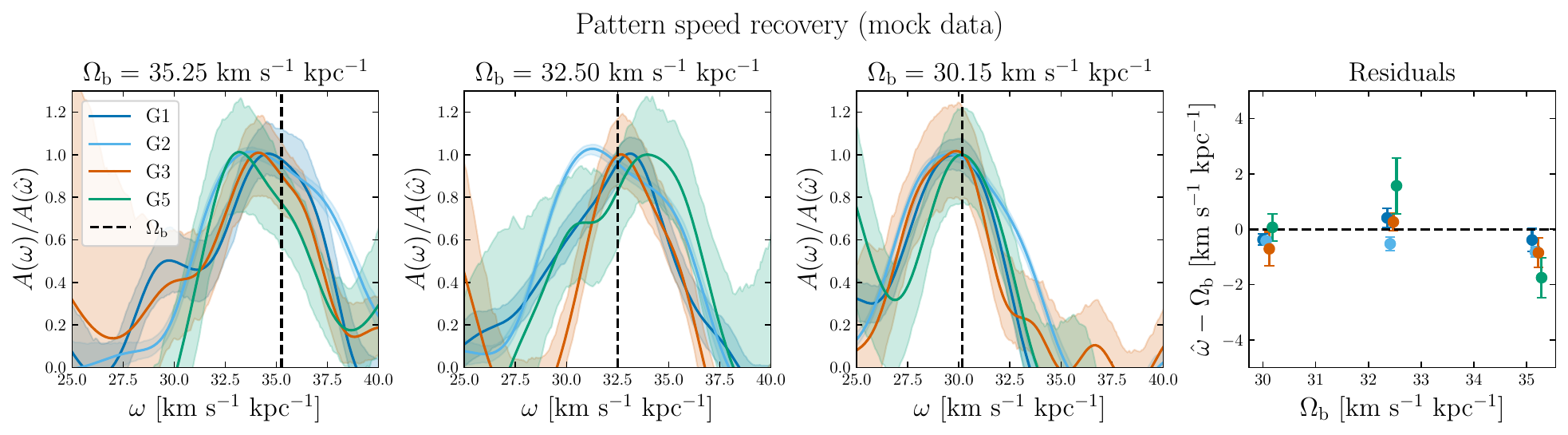}
  \caption{Angle asymmetry function $A(\omega)$ for the mock data in three simulation snapshots at different pattern speeds. The curves are normalised by their values at the peak $A(\hat{\omega})$, and the bootstrap uncertainties are shown with shaded bands. The true pattern speeds are marked with dashed lines. The right-hand panel shows the differences between the peak locations and the true pattern speed in each snapshot. These are typically less than $\sim1\,\kmskpc$ apart for most groups, though slightly larger for group 5.}
   \label{fig:pattern_speed_peaks}
\end{figure*}
We show the $(L_z,E)$ space split by metallicity [M/H] in Fig.~\ref{fig:IoM_space_metallicity}, again coloured by outward-moving fraction. Metallicities are taken from the preliminary catalogue of stellar parameters and abundances derived by \citet[][see also Ji et al. in prep]{ji2026} from \textit{Gaia} DR4 XP spectra. We remove variable stars and those which do not pass the catalogue's crowding cut, and use their step 1 metallicity estimates [M/H]. Fig.~\ref{fig:IoM_space_metallicity} demonstrates that the groups identified in Fig.~\ref{fig:IoM_space} are present across a very wide range of metallicities. Group 2 is very clear in every bin, from $\mathrm{[M/H]}<-2$ to $\mathrm{[M/H]}>0$. Similarly, group 1 only disappears in the highest [M/H] bin due to the lack of metal-rich stars on low-$L_z$ orbits, and is visible as low as $\mathrm{[M/H]}<-2$. We therefore disagree with the conclusion of \citet{zhu2026} that the asymmetry in group 1 is driven by metal-rich \textit{in situ} stars. The other groups are virtually always visible wherever their region of phase space is populated.

In summary, the moving groups listed in Table~\ref{tab:moving_groups} do not show a preference for any particular metallicity. This provides strong evidence that they have a dynamical origin, so we can confidently associate them with bar resonances.
\begin{figure*}
  \centering
  \includegraphics[width=\textwidth]{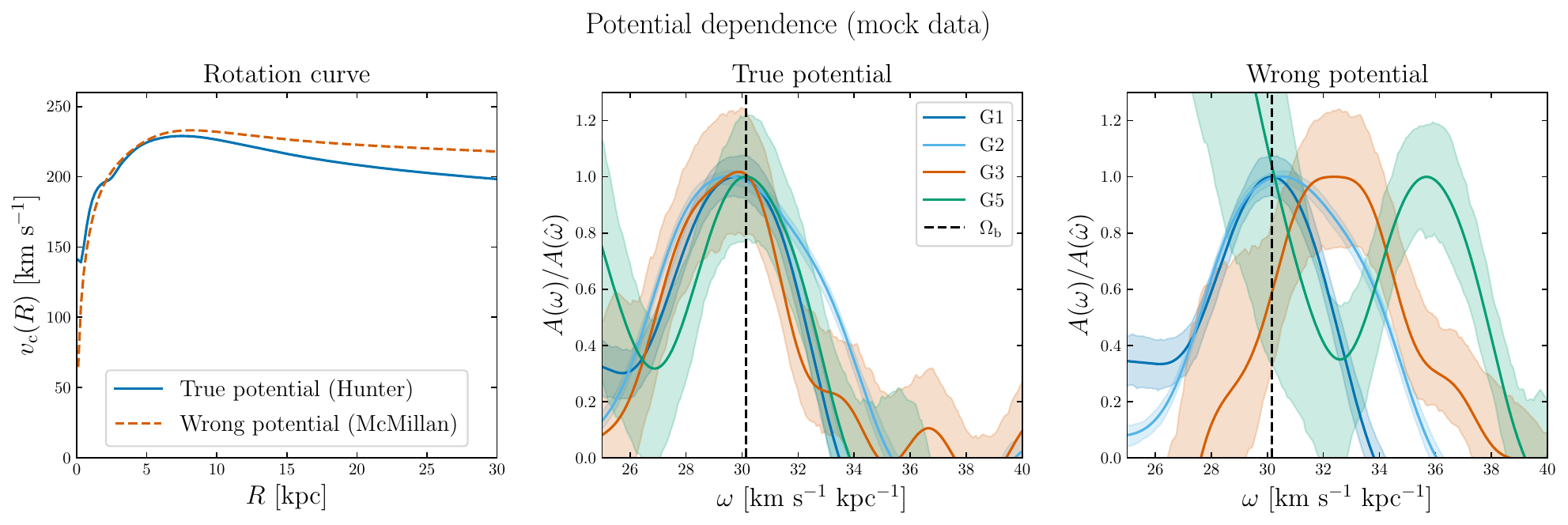}
  \caption{Dependence of $A(\omega)$ peak locations on the Galactic potential. \textbf{Left-hand panel:} rotation curves of the true simulation potential \citep{hunter2024} and another widely used Milky Way model, from \citet{mcmillan17}. \textbf{Middle and right-hand panels:} $A(\omega)$ for each group in the true and wrong \citep{mcmillan17} potentials respectively. Using the incorrect potential results in the different curves peaking at different frequencies.}
   \label{fig:wrong_potential}
\end{figure*}
\section{Method}\label{section:method}
We now use the moving groups to constrain the potential of the Milky Way and the pattern speed of the bar. We first describe our method of locating the resonances in frequency space, and of using them as probes of the potential. We then apply the method to mock data generated from our simulation.
\subsection{Location of resonances}
We use the non-uniformity of the distribution of slow angle $\thetas$ to constrain the bar's pattern speed and the Galactic potential. In a phase-mixed non-resonant population of stars, the distribution of $\thetas$ is uniform between 0 and $2\pi$. In other words, the average $\sin\thetas$ over all stars in a large phase-mixed sample would be very small. If this is not the case, it provides evidence of non-equilibrium or resonances.

However, spatial selection effects will also cause $\thetas$ to be clustered around a particular angle. This causes difficulties when using angles to locate resonances \citep{trick2022}. We can solve this problem by using a quantity which is not affected by the selection function. This can be achieved by defining a variable that averages to zero when averaged over velocities only. When the radial and vertical velocity components of a star are reversed ($v_R\to-v_R$, $v_z\to-v_z$), the angles transform according to $(\theta_r,\theta_\phi)\to(-\theta_r,2\phi-\theta_\phi)$. We define the new angle variable,
\begin{equation}
    \Theta\equiv l\theta_r+m(\theta_\phi-\phi),
\end{equation} 
which transforms according to $\Theta\to-\Theta$ when a star's radial and vertical velocities are reversed. This suggests that we define the new quantity,
\begin{equation}
    s^{(l,m)}\equiv\sin\left[l\theta_r+m(\theta_\phi-\phi)\right].
\end{equation}
The average of $s^{(l,m)}$ over velocities will tend to zero for a large phase-mixed population, even with a spatial selection function. We can therefore use the average of $s^{(l,m)}$ as a measure of non-uniformity in angle space. Note that calculating $\Theta$ and $s^{(l,m)}$ requires no knowledge of the bar's orientation.

In order to calculate the locations of frequency space where the angle space is least uniform, we define the resonant frequencies corresponding to each resonance,
\begin{equation}
    \Omega_{\mathrm{res}}^{(l,m)}\equiv\Omega_{\phi}+\frac{l}{m}\Omega_{r}.
\end{equation}
This is equal to the value of the pattern speed $\Omegab$ required for the star to lie exactly on the $(l,m)$ resonance. We calculate frequencies by directly integrating the stars' orbits for $\approx8$~Gyr in the trial axisymmetric potential model. The azimuthal frequency $\Omega_\phi$ is the mean rate of change of the unwrapped azimuth $\phi$, while the radial frequency $\Omega_r$ is the dominant peak in the power spectrum of the radius $r(t)$. The angles are then calculated from the frequencies and orbital phases. 

We estimate the pattern speed by locating the value of $\Omegares$ at which the $v_R$ distribution is least symmetric. This can be repeated for multiple resonances; the requirement that each resonance give the same pattern speed can be used to constrain the Galactic potential. We define the kernel,
\begin{equation}
    K_i^{(l,m)}(\omega)\equiv\exp\left[-\frac{\left(\Omega_{\mathrm{res},i}^{(l,m)}-\omega\right)^2}{2w^2}\right],
\end{equation}
where $w=1\,\kmskpc$ is a fixed frequency window. Our measure of asymmetry as a function of frequency is the weighted mean of $s^{(l,m)}$,
\begin{equation}
A_{(l,m)}(\omega) = \pm\frac{\sum_i K_i^{(l,m)}(\omega)\,s_i^{(l,m)}}{\sum_i K_i^{(l,m)}(\omega)},
\end{equation}
where the sign is chosen for each moving group such that $A_{(l,m)}(\omega)$ is positive at its peak. We refer to $A_{(l,m)}(\omega)$ as the \textit{angle asymmetry function}, and write it as $A(\omega)$ where the resonance is clear from the context.

We calculate $A_{(l,m)}(\omega)$ for a set of halo moving groups. We use groups 1 and 2 (associated with the CR), group 3 (OLR), and group 5 (1:1). We choose not to use group 4 (high-$L_z$ OLR) because it has comparatively few stars. We also exclude group 6 because it does not have a strong analogue in the simulation, nor a clear upper edge in the data. In the calculation we use stars in the angular momentum range $L_z=100-600\,\kpckms$ for groups 1 and 3, $L_z=800-1700\,\kpckms$ for group 2, and $L_z=100-500\,\kpckms$ for group 5. We additionally exclude stars which lie closer in energy to the centroid of a neighbouring group (above or below). For group 5 we place this cut at one third of the way to group 3, in order to obtain a cleaner measurement. In the data, this centroid is defined as the peak of the $v_R$ asymmetry as a function of energy within the group's $L_z$ range. These centroids approximately agree with the values in Table~\ref{tab:moving_groups}. In the simulation we instead use the median energy of stars within $1\,\kmskpc$ of the associated resonance. These two approaches give very similar results.

We plot the angle asymmetry function in the simulation sample in Fig.~\ref{fig:pattern_speed_peaks}, using the analogues of each moving group. The first three panels from the left show $A_{(l,m)}(\omega)$ at three different snapshots, across which the bar's pattern speed decreases. The shaded bands indicate the 16th--84th percentile ranges from bootstrap resampling of the simulated stars. The black dashed lines mark the true pattern speed $\Omegab$ in each snapshot. The frequencies $\hat{\omega}$ at which $A(\omega)$ peaks lie very close to $\Omegab$ in each snapshot. In the right-hand panel we plot the difference between each peak and $\Omegab$ vs. the true $\Omegab$, with bootstrap uncertainties marked with error bars. While $\Omegab$ does not always lie within the error bars, in each case the offsets are small ($|\hat{\omega}-\Omegab|\lesssim1\,\kmskpc$ for most groups, $|\hat{\omega}-\Omegab|\lesssim2\,\kmskpc$ for group 5). The peak positions are therefore a good measure of the pattern speed.

\subsection{Potential and pattern speed fit}
Fig.~\ref{fig:pattern_speed_peaks} shows $A_{(l,m)}(\omega)$ calculated in the true (azimuthally averaged) potential in the simulation. However, if the incorrect potential is used, the calculated frequencies and therefore $\Omega_\mathrm{res}^{(l,m)}$ will be incorrect. This means that different resonances will not necessarily show peaks in the same location. In particular, the OLR and 1:1 in the halo reach larger radii than the CR, so the differences in their peak positions are sensitive to the mass enclosed between their apocentres. This is illustrated in Fig.~\ref{fig:wrong_potential}, where we repeat the calculation of $A_{(l,m)}(\omega)$ in the incorrect potential. The left-hand panel shows the rotation curves of the true potential \citep[from][]{hunter2024}, and another widely used model of the Milky Way \citep{mcmillan17}. The \citet{mcmillan17} potential has a slightly higher mass enclosed outside the Sun's radius. The middle panel repeats the third panel of Fig.~\ref{fig:pattern_speed_peaks}, and shows the results in the correct potential. The right-hand panel shows the same calculations in the \citet{mcmillan17} potential. While the peaks of curves for groups 1 and 2 still lie very close to the true pattern speed, the others peak at a higher value of $\omega$. This is because the higher enclosed mass of this potential results in higher calculated orbital frequencies. The difference in peak positions is therefore highly sensitive to the rotation curve of the Milky Way, even between two widely used models.\footnote{An audio-visual demonstration of this concept can be found at \url{https://youtu.be/3EJtmq5CCT4}.}

This observation suggests a method for constraining the Milky Way's potential and pattern speed using the resonances. In a trial potential with a set of parameters $\boldsymbol{\theta}$, we calculate the orbital frequencies of each star, and compute the functions $A_{(l,m)}(\omega)$ for each moving group (indexed by $k$). We then locate the peak positions $\hat{\omega}_k(\boldsymbol{\theta})$, using the highest local maximum within a search window, refined to the centroid of the curve above 80\% of that maximum. We calculate the peak locations' bootstrap uncertainties $\sigma_{k,\mathrm{boot}}(\boldsymbol{\theta})$ using 300 resamples of the stars.
\begin{figure*}
  \centering
  \includegraphics[width=\textwidth]{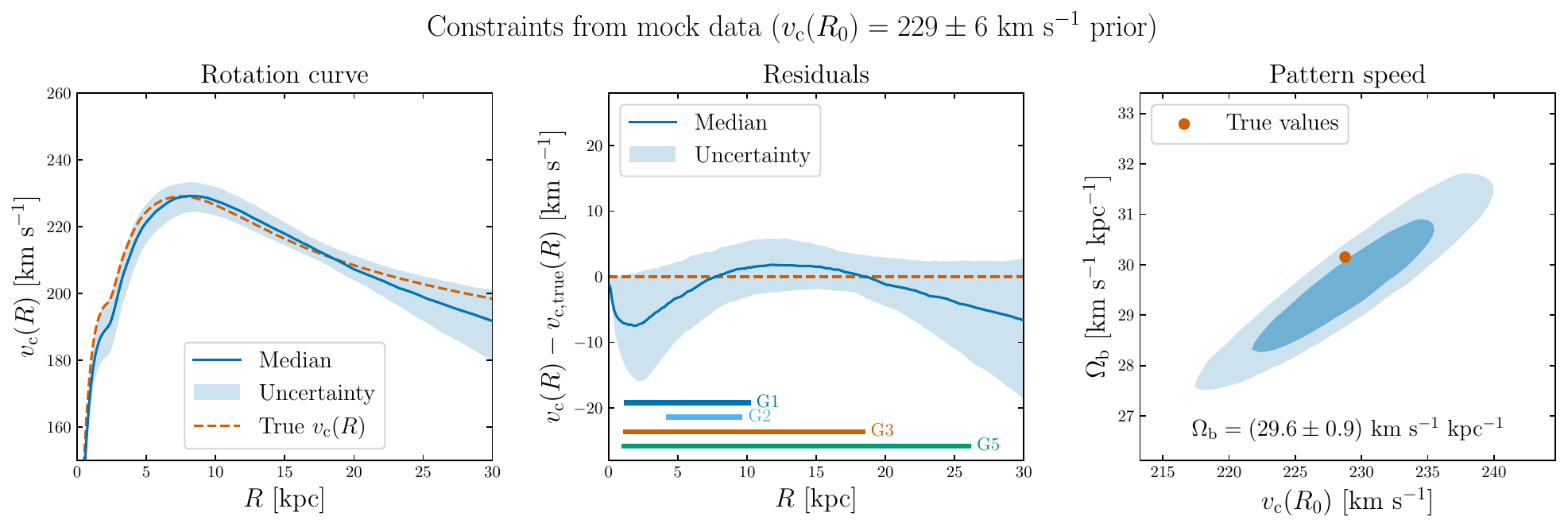}
  \caption{Constraints inferred from the mock data, with true values for comparison. \textbf{Left-hand panel:} inferred rotation curve with its 16th--84th percentile range marked as its uncertainty. The true curve from the \citet{hunter2024} potential is shown with a dashed line. \textbf{Middle panel:} difference between the inferred rotation curve and the truth. The coloured bands at the bottom indicate the typical radial ranges explored by stars in each of the four moving groups. \textbf{Right-hand panel:} joint posterior on the pattern speed $\Omegab$ and the local circular velocity $v_\mathrm{c}(R_0)$. The bands show the 68\% and 95\% credible regions, and the true values are marked. Both the inferred rotation curve and pattern speed are consistent with the true values within their uncertainties.}
   \label{fig:sim_constraints}
\end{figure*}

We also need to include additional systematic uncertainties. This is demonstrated by the right-hand panel of Fig.~\ref{fig:pattern_speed_peaks}, which shows that the bootstrap errors on the peak locations are often not wide enough to include the true $\Omegab$. We estimate the systematic uncertainty for each group separately as follows. We first repeat the calculations in Fig.~\ref{fig:pattern_speed_peaks} for six different realisations of the mock errors, at each of the three simulation snapshots. We discard peaks lying more than $4\,\kmskpc$ from the true $\Omegab$. For each group we then calculate the root mean square offset of the peak location from the true $\Omegab$, and subtract off the median bootstrap error in quadrature to give the estimate for that group's systematic uncertainty, $\sigma_{k,\mathrm{sys}}$. For groups 1, 2, 3, and 5, the systematic uncertainties are 0, 0.68, 0.39, and 1.61 $\kmskpc$ respectively. The value for group 1 is set to zero because the bootstrap error was sufficient to account for the spread in peak locations. The total uncertainty in the peak location is then given by adding the model-dependent bootstrap uncertainty to the systematic uncertainty in quadrature,
\begin{equation}
    \sigma_k^2(\boldsymbol{\theta})=\sigma_{k,\mathrm{boot}}^2(\boldsymbol{\theta})+\sigma_{k,\mathrm{sys}}^2.
\end{equation}
\subsubsection{Potential model}
We use a similar potential model to \citet{dillamore2025}, but with a more flexible dark matter halo model. The total potential is
\begin{equation}
    \Phi(\boldsymbol{r};\boldsymbol{\theta})=\Phi_\mathrm{baryon}(R,z)+\Phi_\mathrm{einasto}(r;\boldsymbol{\theta}),
\end{equation}
where we fix the baryonic potential and allow the parameters of the dark matter halo $\boldsymbol{\theta}$ to vary. We use the baryonic components of the \citet{hunter2024} potential, and an Einasto dark matter halo \citep{einasto1965}. This is described by the density profile
\begin{equation}
    \rho_\mathrm{einasto}(r)\propto\exp\left(-(r/r_\mathrm{s})^\alpha\right),
\end{equation}
where $r_\mathrm{s}$ and $\alpha$ are the scale radius and shape parameter respectively. Varying the shape allows us to test potentials with steeply declining outer rotation curves, as claimed by various recent studies \citep[e.g.][]{ou2024}. Instead of scale radius and density normalisation, we choose to parametrise the halo with the total potential's circular speed at the Sun's radius, $\vcsun$, and the corresponding value at $r=20$~kpc, $\vcout$. The logarithm of the shape parameter $\alpha$ is the last component of the potential parameter vector $\boldsymbol{\theta}=(\vcsun,\vcout,\log\alpha)$, and the pattern speed $\Omegab$ is the final parameter in the fit.
\subsubsection{Likelihood}
We define a log-likelihood based on the distance between the resonances' peaks and the pattern speed,
\begin{equation}
    \mathrm{log}\mathcal{L}(\boldsymbol{\theta},\Omegab)=-\frac{1}{2}\sum_k\left[\frac{(\hat{\omega}_k(\boldsymbol{\theta})-\Omegab)^2}{\sigma_k^2(\boldsymbol{\theta})}+\mathrm{log}(2\pi\sigma_k^2(\boldsymbol{\theta}))\right].\label{eq:likelihood}
\end{equation}
The stars' frequencies and angles are expensive to calculate, so we estimate the likelihood by evaluating
$\hat{\omega}_k$ over a set of potentials in $\boldsymbol{\theta}$ space. These are chosen using a Sobol sequence \citep{sobol1967}, with unphysical potentials discarded, until 40 remain. We then perform weighted least-squares fits of quadratic surfaces to $\hat{\omega}_k$, which allow us to estimate their value at any point in the space spanned by the potential nodes. This is repeated with each bootstrap resample to obtain the parameter-dependent peak uncertainty, $\sigma_{k,\mathrm{boot}}(\boldsymbol{\theta})$. We can then calculate the likelihood anywhere in the 4D parameter space $(\boldsymbol{\theta},\Omegab)$ using equation~\eqref{eq:likelihood}.
\subsubsection{Priors}
The potential constraint relies only on matching the positions of peaks in frequency space. This results in a degeneracy between the pattern speed and the local circular velocity $v_\mathrm{c}(R_0)$. We therefore choose to use a Gaussian prior on $\vcsun$, which will allow us to constrain $\Omegab$ and the shape of the rotation curve at larger radii. For the mock data we use the prior from \citet{eilers2019}, which is $\vcsun=(229\pm6)\,\mathrm{km}\,\mathrm{s}^{-1}$, where the uncertainty includes the reported systematic error. This is centred on the true value of $\vcsun$ used in the \citet{hunter2024} potential.

For the real data we use $\vcsun=(234\pm6)\,\mathrm{km}\,\mathrm{s}^{-1}$ to cover a larger range of different measurements \citep{bland-hawthorn2016,huntvasiliev}. This higher value reflects the larger distance from the Sun to the Galactic centre ($R_0=8.277$~kpc) reported by \citet{gravity2021}, compared to the earlier value of $R_0=8.122$~kpc derived by \citet{gravity2018} and used by \citet{eilers2019}.

We use uniform priors for the other three parameters (i.e. log-uniform in $\alpha$), with $\alpha$ in the range $0.10<\alpha<1.41$. The minimum is less than typical values of $\alpha\approx0.17$ found in $\Lambda$CDM haloes in cosmological simulations \citep{navarro2004,gao2008}, while the maximum is $\sim$1.5 times larger than the value of $\alpha\approx0.91$ fitted by \citet{ou2024} to their steeply declining rotation curve measurements. This range is therefore able to describe a wide variety of profiles. We check that the ranges of the $\vcsun$ and $\vcout$ priors (and the span of the Sobol nodes) are sufficiently wide that they do not significantly affect the posterior.
\subsubsection{Posterior}
We calculate the log-posterior from the sum of the log-likelihood and log-prior. For a given $\boldsymbol{\theta}$, the likelihood is Gaussian in $\Omegab$, so $\Omegab$ can be marginalised over analytically. We then draw samples of $\boldsymbol{\theta}$ from the posterior using a random-walk Metropolis algorithm \citep{metropolis1953}. This is run for $1.2\times10^5$ steps, of which the first $3\times10^4$ are discarded as a burn-in. A sample of $\Omegab$ is drawn at each step from its conditional Gaussian distribution. This gives us a sample of the posterior in the 4D parameter space.
\begin{figure}
  \centering
  \includegraphics[width=\columnwidth]{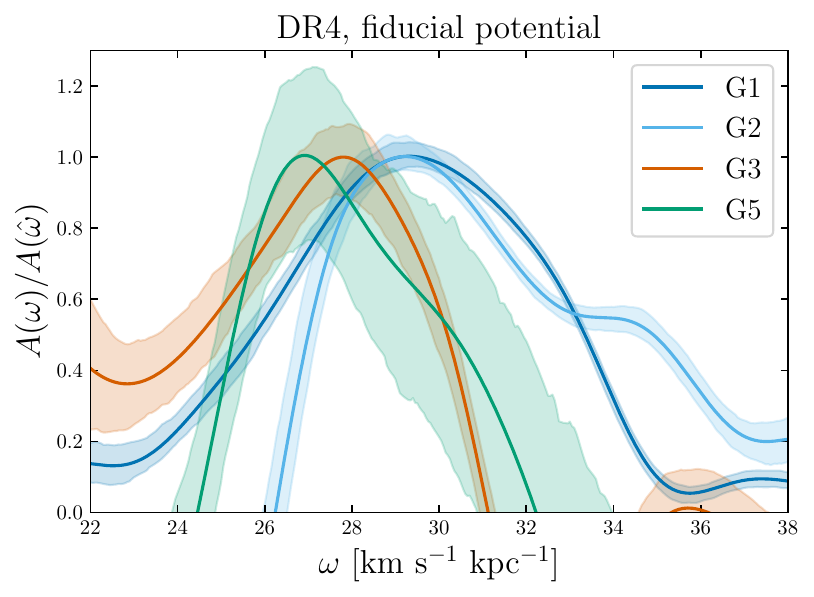}
  \caption{Curves of the angle asymmetry function $A(\omega)$ for each group in the fiducial potential. The CR groups (1 and 2) both peak at $\omega\approx29-30\,\kmskpc$, suggesting that the pattern speed is close to this value. However, the higher energy groups (3 and 5) peak at a lower value of $\omega$, hinting that the \citet{hunter2024} potential is not sufficiently massive at larger radii.}
   \label{fig:dr4_peaks_fiducial}
\end{figure}
\begin{figure*}
  \centering
  \includegraphics[width=\textwidth]{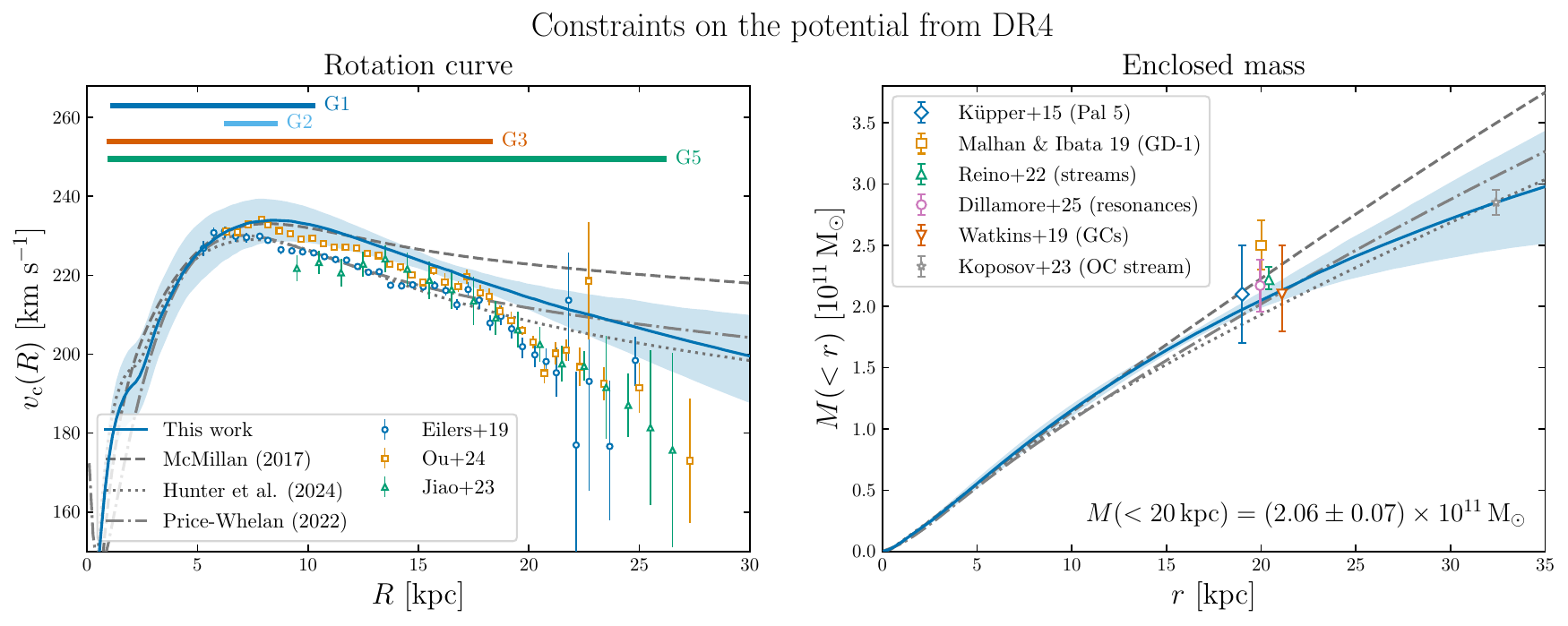}
  \caption{Constraints on the Milky Way's potential from the fit to \textit{Gaia} DR4 data. The left and right-hand panels show the rotation curve and enclosed mass profiles, respectively. As in Fig.~\ref{fig:sim_constraints}, we show typical radial ranges of orbits in each moving group with coloured bands in the left-hand panel. Recent measurements are shown for comparison. These are from \citet{eilers2019}, \citet{ou2024}, and \citet{jiao2023} for the rotation curve, and \citet{kupper2015}, \citet{malhan2019}, \citet{reino2021,reino2022}, \citet{dillamore2025}, \citet{watkins2019}, and \citet{koposov2023} for the mass profile. We also show the widely used potential models from \citet{mcmillan17} and \citet{hunter2024}, and the \textsc{MilkyWayPotential2022} model from \textsc{Gala} \citep{gala}.}
   \label{fig:dr4_potential}
\end{figure*}
\begin{figure*}
  \centering
  \includegraphics[width=\textwidth]{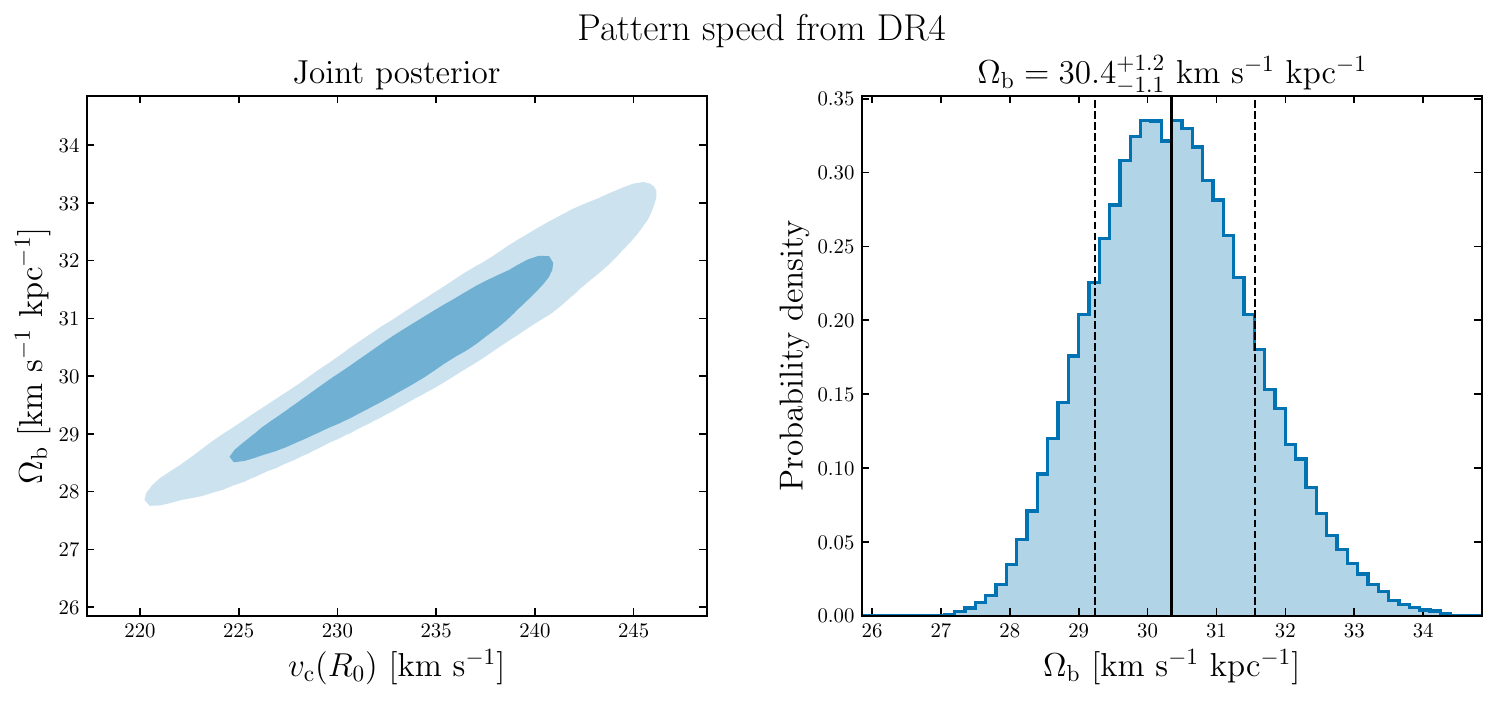}
  \caption{Constraints on the bar's pattern speed from the fit to \textit{Gaia} DR4. \textbf{Left-hand panel:} joint posterior on the local circular velocity $v_\mathrm{c}(R_0)$ and the pattern speed. As shown in Fig.~\ref{fig:sim_constraints}, these quantities are strongly correlated, and the uncertainty on $\Omegab$ is driven by the width of the $v_\mathrm{c}(R_0)$ prior. \textbf{Right-hand panel:} marginalised posterior on $\Omegab$, with the median and 16th and 84th percentiles marked with vertical lines.}
   \label{fig:dr4_pattern_speed}
\end{figure*}
\begin{figure}
  \centering
  \includegraphics[width=\columnwidth]{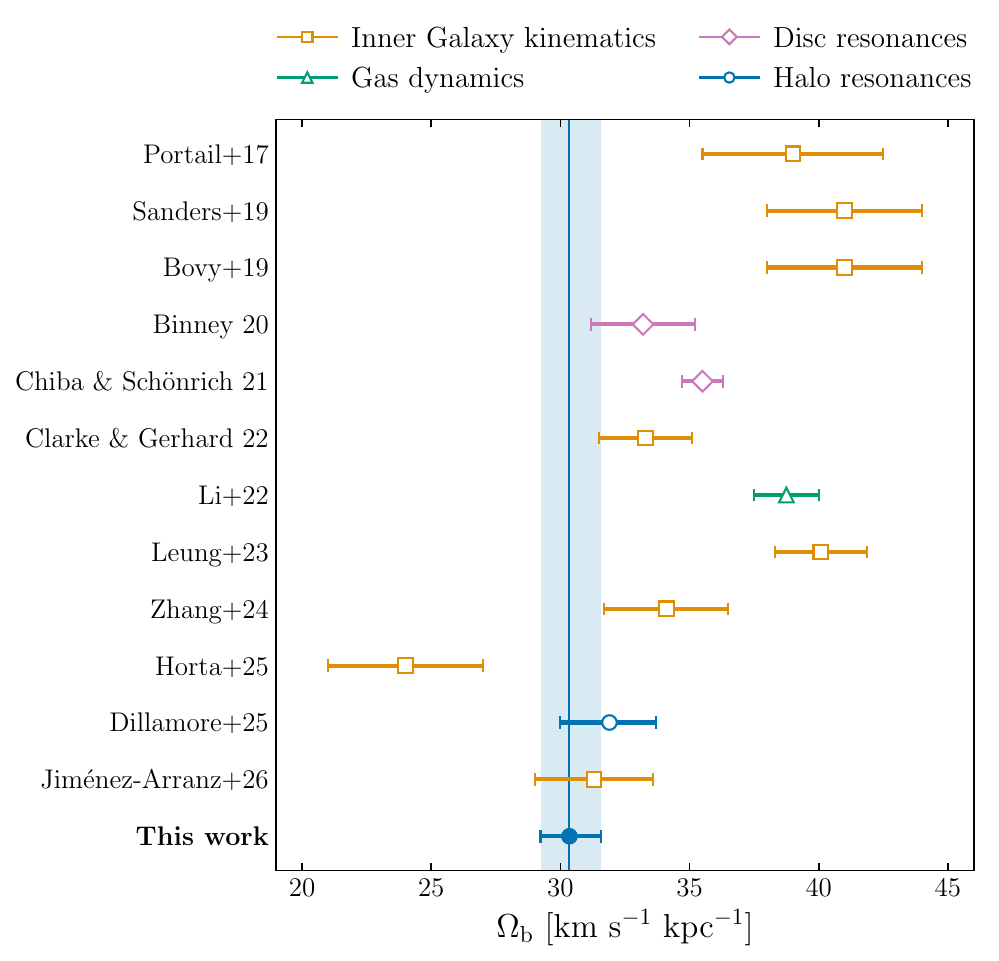}
  \caption{Our constraint on the pattern speed compared to previous works. We divide these according to whether the constraint comes from measuring the kinematics of inner Galaxy stars \citep{Po17,Sa19,bovy2019,Cl22,leung2023,zhang24,horta2024,jimenez-arranz2026}, resonances in the disc \citep{binney2020,chiba2021_treering}, resonances in the halo \citep{dillamore2025}, or gas dynamics \citep{li2022}. Our estimate is lower than a large majority of recent values.}
   \label{fig:pattern_speed_comparison}
\end{figure}
\begin{figure}
  \centering
  \includegraphics[width=\columnwidth]{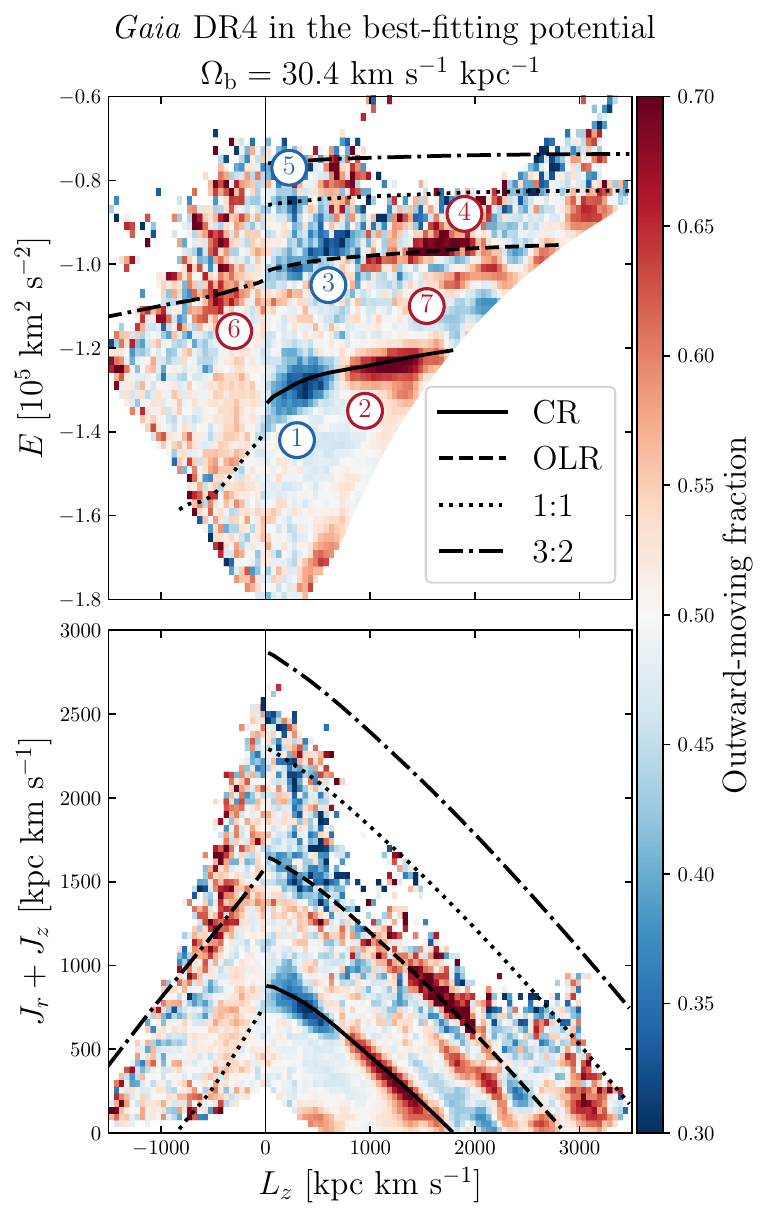}
  \caption{Like Fig.~\ref{fig:IoM_space}, but shown for the DR4 data in the best-fitting potential. The loci of the resonances at the favoured pattern speed of $\Omegab=30.4\,\kmskpc$ are marked. Moving groups 1--6 all lie on resonances in this model, including those not used in the fit (groups 4 and 6).}
   \label{fig:IoM_space_best_fit}
\end{figure}
\subsection{Tests on mock data}
We first test the fit on the mock data from the simulation. The results are shown in Fig.~\ref{fig:sim_constraints}. The rotation curve constraint is shown in the left-hand panel, and its difference from the true curve in the middle panel. The median, 1$\sigma$ uncertainty, and the true curve are all shown. The inferred rotation curve is consistent with the truth across all the range spanned by the resonant orbits (shown with coloured bands at the bottom of the middle panel).

The joint posterior of the local circular velocity $v_\mathrm{c}(R_0)$ and pattern speed $\Omegab$ is shown in the right-hand panel of Fig.~\ref{fig:sim_constraints}. There is a strong correlation between these two quantities. This reflects the fact that our method only constrains their ratio unless we use an informative prior on $v_\mathrm{c}(R_0)$. The true values of both quantities are marked. This point sits on the edge of the 68\% contour, and the true pattern speed of $\Omegab=30.15\,\kmskpc$ is well within the recovered range of $\Omegab=(29.6\pm0.9)\,\kmskpc$. Note however that this relies on the $v_\mathrm{c}(R_0)$ prior being correct. If this is the case, our method successfully recovers both the potential and pattern speed from the mock data.

\section{Results with \textit{Gaia} DR4}\label{section:results}
We apply our method to the sample of stars from \textit{Gaia} DR4. For this fit we impose a stricter radial velocity error cut of $\sigma_\mathrm{los}<5\,\mathrm{km}\,\mathrm{s}^{-1}$, leaving 14,963,275 stars. For group 2 (which extends into the disc) we select a random subsample of 30,000 stars to reduce computational expense.

We first calculate the angle asymmetry function $A(\omega)$ for each moving group in the fiducial \citep{hunter2024} potential. This is shown in Fig.~\ref{fig:dr4_peaks_fiducial}. As in the mock data, each resonance has a clear peak. The curves for groups 1 and 2 peak at $\omega\approx29-30\,\kmskpc$, while the group 3 and 5 peaks are at $\omega\approx28$ and $27\,\kmskpc$ respectively. From our experiment with the mock data in Fig.~\ref{fig:wrong_potential}, this suggests that the \textit{Gaia} data favours a) a pattern speed of $\Omegab\approx30\,\kmskpc$, and b) a rotation curve which is higher than that of the fiducial potential beyond the Solar radius.

We now run the full fit of the potential and pattern speed using DR4 data. We show the posteriors of the fit in Appendix~\ref{section:corner}, and list the parameters and their uncertainties in Table~\ref{tab:posterior}. The constraints are described in more detail below.
\begin{table}
\renewcommand{\arraystretch}{1.3}
\caption{Posteriors of our fit to DR4 data. The median model is listed along with its uncertainty.}
\begin{center}
\begin{tabular}{ c|c|c }
 \hline
Parameter & Median & Uncertainty\\
 \hline
$\Phi_\mathrm{baryon}$ & Same as \citet{hunter2024} & N/A\\
$v_\mathrm{c}(R_0)$ [km s$^{-1}$] & 233.7 & $_{-5.3}^{+5.5}$\\
$v_\mathrm{c}(20\,\mathrm{kpc})$ [km s$^{-1}$] & 214.9 & $_{-3.6}^{+3.4}$\\
$\alpha$ & 0.31 & $_{-0.16}^{+0.36}$\\
$\Omegab$ [$\kmskpc$] & 30.4 & $_{-1.1}^{+1.2}$\\
 \hline
\end{tabular}
\label{tab:posterior}
\end{center}
\end{table}

\subsection{Potential constraint}
We show the constraint on the Milky Way's rotation curve in the left-hand panel of Fig.~\ref{fig:dr4_potential}. As in Fig.~\ref{fig:sim_constraints}, the median and 16th--84th percentile ranges are plotted, and we show typical radial ranges of the moving groups' orbits as coloured bands. The rotation curve is best constrained at $R\approx15-20$~kpc, with $v_\mathrm{c}(20\,\mathrm{kpc})=214.9_{-3.6}^{+3.4}\,\mathrm{km}\,\mathrm{s}^{-1}$. This uncertainty is smaller than both the prior and posterior on $v_\mathrm{c}(R_0)$, and Fig.~\ref{fig:dr4_corner} shows that these values are not correlated. The measurement of the circular speed at 20~kpc is therefore robust against the choice of prior on $v_\mathrm{c}(R_0)$. By contrast, the posterior on $v_\mathrm{c}(R_0)$ itself is very similar to its prior, so our method is unable to constrain the local circular speed.

For comparison we show the \citet{mcmillan17}, \citet{hunter2024}, and \textsc{MilkyWayPotential2022} \citep[implemented in \textsc{Gala};][]{gala} potential models. Our constraint generally sits between these  models; we favour a lower $v_\mathrm{c}(R)$ than \citet{mcmillan17}, but higher than \citet{hunter2024} and \textsc{MilkyWayPotential2022} (at least at $R\lesssim25$~kpc). We also show measurements of the rotation curve from axisymmetric Jeans modelling by \citet{eilers2019}, \citet{jiao2023}, and \citet{ou2024}. These are systematically slightly lower than our constraint up to $R\approx18$~kpc, partly due to our choice of prior. Beyond this radius, the Jeans measurements begin to fall more steeply; this is the `Keplerian decline' reported by \citet{jiao2023}. Although our constraint does not favour this decline, we note that the rotation curve is poorly constrained beyond $R\approx20$~kpc. This is also illustrated in the corner plot of the fit (Fig.~\ref{fig:dr4_corner} in Appendix~\ref{section:corner}), which shows that the shape parameter $\alpha$ is not well-constrained. This is partly because the rotation curve beyond $R\approx20$~kpc relies solely on group 5, which has a comparatively large uncertainty. Hence while we disfavour the steep fall-off reported by \citet{jiao2023} and \citet{ou2024}, our fit cannot definitively rule them out with the current set of resonances.

The right-hand panel of Fig.~\ref{fig:dr4_potential} shows the constraint on the enclosed mass profile. We also show a set of previous measurements. These are from modelling of stellar streams \citep{kupper2015,malhan2019,reino2021,reino2022,koposov2023}, globular clusters \citep{watkins2019}, and bar resonances \citep{dillamore2025}. Our constraint is consistent with most previous measurements, though our value of $M(<20\,\mathrm{kpc})=(2.06\pm0.07)\times10^{11}\mathrm{M}_\odot$ is less massive than that from \citet{malhan2019}. At larger radii, our result is very close to that of \citet{koposov2023}, although we caution that this is an extrapolation of the model beyond the maximum apocentre of the resonances. The mass profile is also poorly constrained at these large radii due to the uncertainty on the Einasto shape parameter $\alpha$.

In summary, our constraint on the potential is generally consistent with previous studies. The rotation curve is very well constrained at $R\approx15-20$~kpc, but is strongly prior-dependent near the Sun and less well constrained at $R\gtrsim20$~kpc.

\subsection{Pattern speed constraint}
We show the constraint on the bar's pattern speed in Fig.~\ref{fig:dr4_pattern_speed}. The left-hand panel shows the joint posterior on $v_\mathrm{c}(R_0)$ and $\Omegab$. The right-hand panel shows the marginalised posterior on $\Omegab$; we infer a pattern speed of $\Omegab=30.4_{-1.1}^{+1.2}\,\kmskpc$. As in the mock data, $v_\mathrm{c}(R_0)$ and $\Omegab$ are strongly correlated, so our inferred pattern speed is highly dependent on the choice of $v_\mathrm{c}(R_0)$ prior.  The left-hand panel shows that the median value of $\Omegab$ increases by $\approx1\,\kmskpc$ for every $5\,\mathrm{km}\,\mathrm{s}^{-1}$ that $v_\mathrm{c}(R_0)$ increases. This is reflected in the quoted uncertainty on $\Omegab$. More quantitatively, the constraint on $\Omegab$ varies with circular velocity according to
\begin{equation}
\begin{split}
\Omega_\mathrm{b} \approx{} & \Big(30.5 \pm 0.3 \\
& + 0.21\left[v_\mathrm{c}(R_0)/\mathrm{km\,s^{-1}} - 234\right]\Big)\,\mathrm{km\,s^{-1}\,kpc^{-1}}.
\end{split}
\end{equation}

We show our constraint on the pattern speed compared to other studies in Fig.~\ref{fig:pattern_speed_comparison}. We use different symbols and colours depending on how the constraints were obtained (e.g. disc resonances or gas dynamics). Most estimates are higher than ours, at $\Omegab\approx33-42\,\kmskpc$. These include studies \citep{binney2020,chiba2021_treering} that associated the Hercules stream with the CR, as we do in our method. This discrepancy may be due to the broad width of the Hercules stream, and the resulting ambiguity in assigning different parts of it to the resonance. Our uncertainty does overlap with that from \citet{binney2020}, and that work also adopted a higher local circular speed of $v_\mathrm{c}(R_0)=239\,\mathrm{km}\,\mathrm{s}^{-1}$. When this is taken into account our results are comfortably consistent.

However, a few recent estimates of $\Omegab$ are lower. Our new result is consistent with the constraint obtained using a similar method by \citet{dillamore2025}. We are also in close agreement with \citet{jimenez-arranz2026}, who found and corrected for biases that could lead to $\Omegab$ being overestimated by $\approx12\,\kmskpc$. \citet{horta2024} used kinematics of stars within the bar to infer a much lower value of $\Omegab=(24\pm3)\,\kmskpc$.

\subsection{Resonances in the best-fitting potential}
Finally, we show the locations of the resonances in our best-fitting potential (i.e. the median of all parameters, as listed in the second column of Table~\ref{tab:posterior}). In Fig.~\ref{fig:IoM_space_best_fit} we reproduce the left-hand column of Fig.~\ref{fig:IoM_space}, but with quantities calculated in the new potential. We also show the loci of the resonances at our median pattern speed of $\Omegab=30.4\,\kmskpc$. As expected, these loci pass through each of the moving groups (1, 2, 3, 5) used in the fit. The other groups we associate with resonances (4 and 6) provide an independent test of the fit. The loci of the OLR and retrograde 3:2 resonance do indeed pass through these other groups. This validates the fit and supports the association of group 4 with the OLR, rather than group 7.

\section{Conclusions}\label{section:conclusions}
We have searched for signatures of bar resonances in the halo of the Milky Way using data from \textit{Gaia} DR4, and used them to constrain the Galactic potential and the pattern speed of the bar. Our principal findings are summarised below.
\begin{enumerate}[label=\textbf{(\roman*)}]
    \item \textbf{Moving groups in the Milky Way's halo.} We identify seven regions of $(L_z,E)$ space which exhibit net radial motion. Six of these \textit{moving groups} are reproduced by a simulation of a halo with a decelerating bar, and are analogous to the well-studied moving groups in the disc (e.g. Hercules stream). The moving groups are trapped in resonances with the bar, as previously discussed by \citet{dillamore2024,dillamore2025}. They are also present across a wide range of metallicities, contrary to the claim of \citet{zhu2026} that the asymmetry is driven by metal-rich stars.

    \item \textbf{Resonances as a probe of the potential and pattern speed.} Based on the simulation, we associate six of the seven moving groups with specific bar resonances. These are the corotation (CR), outer Lindblad (OLR), 1:1, and 3:2 resonances. This allows us to constrain the Galactic potential and bar's pattern speed $\Omegab$ as follows. In a given potential, we calculate the orbital frequencies and angles of each group's constituent stars, and use the group's asymmetry in angle space to locate its centre in frequency space. This allows us to calculate the pattern speed $\Omegab$ required for each group to be trapped in its associated resonance. By mandating that each group gives the same value of $\Omegab$, we can constrain the Galactic potential and $\Omegab$ itself. This method is novel and provides an independent constraint on the potential compared to other approaches.

    \item \textbf{Constraints on the Galactic potential.} Our constraint on the potential is broadly consistent with previous models. We estimate the Galaxy's circular velocity at $R=20$~kpc to be $v_\mathrm{c}(20\,\mathrm{kpc})=214.9_{-3.6}^{+3.4}\,\mathrm{km}\,\mathrm{s}^{-1}$, which is roughly half-way between the \citet{hunter2024} and \citet{mcmillan17} models. With a spherical dark matter halo, this corresponds to an enclosed mass of $M(<20\,\mathrm{kpc})=(2.06\pm0.07)\times10^{11}\mathrm{M}_\odot$. This is consistent with most previous measurements. At $R>20$~kpc the resonances are not able to tightly constrain the rotation curve, but we mildly disfavour the steep decline reported by \citet{jiao2023} and \citet{ou2024}.

    \item \textbf{Constraint on the bar's pattern speed.} We estimate the pattern speed of the Milky Way's bar to be $\Omegab=30.4_{-1.1}^{+1.2}\,\kmskpc$, with most of the uncertainty resulting from that of the local circular speed, $v_\mathrm{c}(R_0)$. The median value quoted is approximately correct for a circular speed of $v_\mathrm{c}(R_0)=234\,\mathrm{km}\,\mathrm{s}^{-1}$; the estimate increases by $\approx1\,\kmskpc$ for every $5\,\mathrm{km}\,\mathrm{s}^{-1}$ that $v_\mathrm{c}(R_0)$ increases. This value of $\Omegab$ is lower than a large majority of estimates, which typically range from 33 to 42~$\kmskpc$. However, it is fully consistent with the recent measurement by \citet{jimenez-arranz2026}, and with a previous estimate using resonances in the halo by \citet{dillamore2025}.

    \item \textbf{Relation to disc moving groups.} Our value for the pattern speed is consistent with the Hercules stream being associated with the bar's CR. However, the Hat moving group in the disc is at a lower energy than the OLR in our fit. While our model can explain all the clearest moving groups in the halo, other dynamical effects (e.g. spiral arms) may need to be invoked for those in the disc.
\end{enumerate}
Resonances provide an elegant and independent route to constraining the structure and dynamics of the Milky Way. The unprecedented quality of data recently made available in \textit{Gaia} DR4 is allowing the full power of this approach to be realised.

\section*{Acknowledgements}
We thank Denis Erkal, Jason Sanders, and Eugene Vasiliev for useful discussions during this study. 

This work was developed in part at the Gaia DR4 mini sprint, held at the University of Surrey on 3--4 December 2026. Parts of the code were prepared with the help of AI tools (Claude, Anthropic). All results have been checked and the authors take responsibility for the content. A.D. acknowledges support from the Science \& Technology Facilities Council (STFC) (grant UKRI5120). J.H. acknowledges the support of a UKRI Ernest Rutherford Fellowship ST/Z510245/1.

This work has made use of data from the European Space Agency (ESA) mission Gaia (\url{https://www.cosmos.esa.int/gaia}), processed by the Gaia Data Processing and Analysis Consortium (DPAC, \url{https://www.cosmos.esa.int/web/gaia/dpac/consortium}). Funding for the DPAC has been provided by national institutions, in particular the institutions participating in the Gaia Multilateral Agreement.

\section*{Data Availability}

This study uses publicly available data from \textit{Gaia} DR4. Metallicity estimates come from v0.6A of the catalogue by \citet{ji2026}, available at \url{https://doi.org/10.5281/zenodo.25065851}. The code used in this project can be found at \url{https://github.com/adllmr/DR4_halo_resonances}.



\bibliographystyle{mnras}
\bibliography{refs} 

@ARTICLE{Sa19,
       author = {{Sanders}, Jason L. and {Smith}, Leigh and {Evans}, N. Wyn},
        title = "{The pattern speed of the Milky Way bar from transverse velocities}",
      journal = {\mnras},
         year = 2019,
        month = oct,
       volume = {488},
       number = {4},
        pages = {4552-4564},
          doi = {10.1093/mnras/stz1827},
archivePrefix = {arXiv},
       eprint = {1903.02009},
 primaryClass = {astro-ph.GA},
       adsurl = {https://ui.adsabs.harvard.edu/abs/2019MNRAS.488.4552S}
}

@ARTICLE{Cl22,
       author = {{Clarke}, Jonathan P. and {Gerhard}, Ortwin},
        title = "{The pattern speed of the Milky Way bar/bulge from VIRAC and Gaia}",
      journal = {\mnras},
         year = 2022,
        month = may,
       volume = {512},
       number = {2},
        pages = {2171-2188},
          doi = {10.1093/mnras/stac603},
archivePrefix = {arXiv},
       eprint = {2107.10875},
 primaryClass = {astro-ph.GA},
       adsurl = {https://ui.adsabs.harvard.edu/abs/2022MNRAS.512.2171C}
}

@ARTICLE{agama,
       author = {{Vasiliev}, Eugene},
        title = "{AGAMA: action-based galaxy modelling architecture}",
      journal = {\mnras},
         year = 2019,
        month = jan,
       volume = {482},
       number = {2},
        pages = {1525-1544},
          doi = {10.1093/mnras/sty2672},
archivePrefix = {arXiv},
       eprint = {1802.08239},
 primaryClass = {astro-ph.GA},
       adsurl = {https://ui.adsabs.harvard.edu/abs/2019MNRAS.482.1525V}
}

@ARTICLE{belokurov_chevrons,
       author = {{Belokurov}, Vasily and {Vasiliev}, Eugene and {Deason}, Alis J. and {Koposov}, Sergey E. and {Fattahi}, Azadeh and {Dillamore}, Adam M. and {Davies}, Elliot Y. and {Grand}, Robert J.~J.},
        title = "{Energy wrinkles and phase-space folds of the last major merger}",
      journal = {\mnras},
         year = 2023,
        month = feb,
       volume = {518},
       number = {4},
        pages = {6200-6215},
          doi = {10.1093/mnras/stac3436},
archivePrefix = {arXiv},
       eprint = {2208.11135},
 primaryClass = {astro-ph.GA},
       adsurl = {https://ui.adsabs.harvard.edu/abs/2023MNRAS.518.6200B}
}

@ARTICLE{dehnen2000,
       author = {{Dehnen}, Walter},
        title = "{The Effect of the Outer Lindblad Resonance of the Galactic Bar on the Local Stellar Velocity Distribution}",
      journal = {\aj},
         year = 2000,
        month = feb,
       volume = {119},
       number = {2},
        pages = {800-812},
          doi = {10.1086/301226},
archivePrefix = {arXiv},
       eprint = {astro-ph/9911161},
 primaryClass = {astro-ph},
       adsurl = {https://ui.adsabs.harvard.edu/abs/2000AJ....119..800D}
}

@ARTICLE{monari2017,
       author = {{Monari}, Giacomo and {Famaey}, Benoit and {Fouvry}, Jean-Baptiste and {Binney}, James},
        title = "{Distribution functions for resonantly trapped orbits in the Galactic disc}",
      journal = {\mnras},
         year = 2017,
        month = nov,
       volume = {471},
       number = {4},
        pages = {4314-4322},
          doi = {10.1093/mnras/stx1825},
archivePrefix = {arXiv},
       eprint = {1707.05306},
 primaryClass = {astro-ph.GA},
       adsurl = {https://ui.adsabs.harvard.edu/abs/2017MNRAS.471.4314M}
}

@ARTICLE{chiba2021,
       author = {{Chiba}, Rimpei and {Friske}, Jennifer K.~S. and {Sch{\"o}nrich}, Ralph},
        title = "{Resonance sweeping by a decelerating Galactic bar}",
      journal = {\mnras},
         year = 2021,
        month = jan,
       volume = {500},
       number = {4},
        pages = {4710-4729},
          doi = {10.1093/mnras/staa3585},
archivePrefix = {arXiv},
       eprint = {1912.04304},
 primaryClass = {astro-ph.GA},
       adsurl = {https://ui.adsabs.harvard.edu/abs/2021MNRAS.500.4710C}
}

@ARTICLE{gaia,
       author = {{Gaia Collaboration} and {Prusti}, T. and {de Bruijne}, J.~H.~J. and {Brown}, A.~G.~A. and {Vallenari}, A. and {Babusiaux}, C. and {Bailer-Jones}, C.~A.~L. and {Bastian}, U. and {Biermann}, M. and {Evans}, D.~W. and {Eyer}, L. and {Jansen}, F. and {Jordi}, C. and {Klioner}, S.~A. and {Lammers}, U. and {Lindegren}, L. and {Luri}, X. and {Mignard}, F. and {Milligan}, D.~J. and {Panem}, C. and {Poinsignon}, V. and {Pourbaix}, D. and {Randich}, S. and {Sarri}, G. and {Sartoretti}, P. and {Siddiqui}, H.~I. and {Soubiran}, C. and {Valette}, V. and {van Leeuwen}, F. and {Walton}, N.~A. and {Aerts}, C. and {Arenou}, F. and {Cropper}, M. and {Drimmel}, R. and {H{\o}g}, E. and {Katz}, D. and {Lattanzi}, M.~G. and {O'Mullane}, W. and {Grebel}, E.~K. and {Holland}, A.~D. and {Huc}, C. and {Passot}, X. and {Bramante}, L. and {Cacciari}, C. and {Casta{\~n}eda}, J. and {Chaoul}, L. and {Cheek}, N. and {De Angeli}, F. and {Fabricius}, C. and {Guerra}, R. and {Hern{\'a}ndez}, J. and {Jean-Antoine-Piccolo}, A. and {Masana}, E. and {Messineo}, R. and {Mowlavi}, N. and {Nienartowicz}, K. and {Ord{\'o}{\~n}ez-Blanco}, D. and {Panuzzo}, P. and {Portell}, J. and {Richards}, P.~J. and {Riello}, M. and {Seabroke}, G.~M. and {Tanga}, P. and {Th{\'e}venin}, F. and {Torra}, J. and {Els}, S.~G. and {Gracia-Abril}, G. and {Comoretto}, G. and {Garcia-Reinaldos}, M. and {Lock}, T. and {Mercier}, E. and {Altmann}, M. and {Andrae}, R. and {Astraatmadja}, T.~L. and {Bellas-Velidis}, I. and {Benson}, K. and {Berthier}, J. and {Blomme}, R. and {Busso}, G. and {Carry}, B. and {Cellino}, A. and {Clementini}, G. and {Cowell}, S. and {Creevey}, O. and {Cuypers}, J. and {Davidson}, M. and {De Ridder}, J. and {de Torres}, A. and {Delchambre}, L. and {Dell'Oro}, A. and {Ducourant}, C. and {Fr{\'e}mat}, Y. and {Garc{\'\i}a-Torres}, M. and {Gosset}, E. and {Halbwachs}, J. -L. and {Hambly}, N.~C. and {Harrison}, D.~L. and {Hauser}, M. and {Hestroffer}, D. and {Hodgkin}, S.~T. and {Huckle}, H.~E. and {Hutton}, A. and {Jasniewicz}, G. and {Jordan}, S. and {Kontizas}, M. and {Korn}, A.~J. and {Lanzafame}, A.~C. and {Manteiga}, M. and {Moitinho}, A. and {Muinonen}, K. and {Osinde}, J. and {Pancino}, E. and {Pauwels}, T. and {Petit}, J. -M. and {Recio-Blanco}, A. and {Robin}, A.~C. and {Sarro}, L.~M. and {Siopis}, C. and {Smith}, M. and {Smith}, K.~W. and {Sozzetti}, A. and {Thuillot}, W. and {van Reeven}, W. and {Viala}, Y. and {Abbas}, U. and {Abreu Aramburu}, A. and {Accart}, S. and {Aguado}, J.~J. and {Allan}, P.~M. and {Allasia}, W. and {Altavilla}, G. and {{\'A}lvarez}, M.~A. and {Alves}, J. and {Anderson}, R.~I. and {Andrei}, A.~H. and {Anglada Varela}, E. and {Antiche}, E. and {Antoja}, T. and {Ant{\'o}n}, S. and {Arcay}, B. and {Atzei}, A. and {Ayache}, L. and {Bach}, N. and {Baker}, S.~G. and {Balaguer-N{\'u}{\~n}ez}, L. and {Barache}, C. and {Barata}, C. and {Barbier}, A. and {Barblan}, F. and {Baroni}, M. and {Barrado y Navascu{\'e}s}, D. and {Barros}, M. and {Barstow}, M.~A. and {Becciani}, U. and {Bellazzini}, M. and {Bellei}, G. and {Bello Garc{\'\i}a}, A. and {Belokurov}, V. and {Bendjoya}, P. and {Berihuete}, A. and {Bianchi}, L. and {Bienaym{\'e}}, O. and {Billebaud}, F. and {Blagorodnova}, N. and {Blanco-Cuaresma}, S. and {Boch}, T. and {Bombrun}, A. and {Borrachero}, R. and {Bouquillon}, S. and {Bourda}, G. and {Bouy}, H. and {Bragaglia}, A. and {Breddels}, M.~A. and {Brouillet}, N. and {Br{\"u}semeister}, T. and {Bucciarelli}, B. and {Budnik}, F. and {Burgess}, P. and {Burgon}, R. and {Burlacu}, A. and {Busonero}, D. and {Buzzi}, R. and {Caffau}, E. and {Cambras}, J. and {Campbell}, H. and {Cancelliere}, R. and {Cantat-Gaudin}, T. and {Carlucci}, T. and {Carrasco}, J.~M. and {Castellani}, M. and {Charlot}, P. and {Charnas}, J. and {Charvet}, P. and {Chassat}, F. and {Chiavassa}, A. and {Clotet}, M. and {Cocozza}, G. and {Collins}, R.~S. and {Collins}, P. and {Costigan}, G. and {Crifo}, F. and {Cross}, N.~J.~G. and {Crosta}, M. and {Crowley}, C. and {Dafonte}, C. and {Damerdji}, Y. and {Dapergolas}, A. and {David}, P. and {David}, M. and {De Cat}, P. and {de Felice}, F. and {de Laverny}, P. and {De Luise}, F. and {De March}, R. and {de Martino}, D. and {de Souza}, R. and {Debosscher}, J. and {del Pozo}, E. and {Delbo}, M. and {Delgado}, A. and {Delgado}, H.~E. and {di Marco}, F. and {Di Matteo}, P. and {Diakite}, S. and {Distefano}, E. and {Dolding}, C. and {Dos Anjos}, S. and {Drazinos}, P. and {Dur{\'a}n}, J. and {Dzigan}, Y. and {Ecale}, E. and {Edvardsson}, B. and {Enke}, H. and {Erdmann}, M. and {Escolar}, D. and {Espina}, M. and {Evans}, N.~W. and {Eynard Bontemps}, G. and {Fabre}, C. and {Fabrizio}, M. and {Faigler}, S. and {Falc{\~a}o}, A.~J. and {Farr{\`a}s Casas}, M. and {Faye}, F. and {Federici}, L. and {Fedorets}, G. and {Fern{\'a}ndez-Hern{\'a}ndez}, J. and {Fernique}, P. and {Fienga}, A. and {Figueras}, F. and {Filippi}, F. and {Findeisen}, K. and {Fonti}, A. and {Fouesneau}, M. and {Fraile}, E. and {Fraser}, M. and {Fuchs}, J. and {Furnell}, R. and {Gai}, M. and {Galleti}, S. and {Galluccio}, L. and {Garabato}, D. and {Garc{\'\i}a-Sedano}, F. and {Gar{\'e}}, P. and {Garofalo}, A. and {Garralda}, N. and {Gavras}, P. and {Gerssen}, J. and {Geyer}, R. and {Gilmore}, G. and {Girona}, S. and {Giuffrida}, G. and {Gomes}, M. and {Gonz{\'a}lez-Marcos}, A. and {Gonz{\'a}lez-N{\'u}{\~n}ez}, J. and {Gonz{\'a}lez-Vidal}, J.~J. and {Granvik}, M. and {Guerrier}, A. and {Guillout}, P. and {Guiraud}, J. and {G{\'u}rpide}, A. and {Guti{\'e}rrez-S{\'a}nchez}, R. and {Guy}, L.~P. and {Haigron}, R. and {Hatzidimitriou}, D. and {Haywood}, M. and {Heiter}, U. and {Helmi}, A. and {Hobbs}, D. and {Hofmann}, W. and {Holl}, B. and {Holland}, G. and {Hunt}, J.~A.~S. and {Hypki}, A. and {Icardi}, V. and {Irwin}, M. and {Jevardat de Fombelle}, G. and {Jofr{\'e}}, P. and {Jonker}, P.~G. and {Jorissen}, A. and {Julbe}, F. and {Karampelas}, A. and {Kochoska}, A. and {Kohley}, R. and {Kolenberg}, K. and {Kontizas}, E. and {Koposov}, S.~E. and {Kordopatis}, G. and {Koubsky}, P. and {Kowalczyk}, A. and {Krone-Martins}, A. and {Kudryashova}, M. and {Kull}, I. and {Bachchan}, R.~K. and {Lacoste-Seris}, F. and {Lanza}, A.~F. and {Lavigne}, J. -B. and {Le Poncin-Lafitte}, C. and {Lebreton}, Y. and {Lebzelter}, T. and {Leccia}, S. and {Leclerc}, N. and {Lecoeur-Taibi}, I. and {Lemaitre}, V. and {Lenhardt}, H. and {Leroux}, F. and {Liao}, S. and {Licata}, E. and {Lindstr{\o}m}, H.~E.~P. and {Lister}, T.~A. and {Livanou}, E. and {Lobel}, A. and {L{\"o}ffler}, W. and {L{\'o}pez}, M. and {Lopez-Lozano}, A. and {Lorenz}, D. and {Loureiro}, T. and {MacDonald}, I. and {Magalh{\~a}es Fernandes}, T. and {Managau}, S. and {Mann}, R.~G. and {Mantelet}, G. and {Marchal}, O. and {Marchant}, J.~M. and {Marconi}, M. and {Marie}, J. and {Marinoni}, S. and {Marrese}, P.~M. and {Marschalk{\'o}}, G. and {Marshall}, D.~J. and {Mart{\'\i}n-Fleitas}, J.~M. and {Martino}, M. and {Mary}, N. and {Matijevi{\v{c}}}, G. and {Mazeh}, T. and {McMillan}, P.~J. and {Messina}, S. and {Mestre}, A. and {Michalik}, D. and {Millar}, N.~R. and {Miranda}, B.~M.~H. and {Molina}, D. and {Molinaro}, R. and {Molinaro}, M. and {Moln{\'a}r}, L. and {Moniez}, M. and {Montegriffo}, P. and {Monteiro}, D. and {Mor}, R. and {Mora}, A. and {Morbidelli}, R. and {Morel}, T. and {Morgenthaler}, S. and {Morley}, T. and {Morris}, D. and {Mulone}, A.~F. and {Muraveva}, T. and {Musella}, I. and {Narbonne}, J. and {Nelemans}, G. and {Nicastro}, L. and {Noval}, L. and {Ord{\'e}novic}, C. and {Ordieres-Mer{\'e}}, J. and {Osborne}, P. and {Pagani}, C. and {Pagano}, I. and {Pailler}, F. and {Palacin}, H. and {Palaversa}, L. and {Parsons}, P. and {Paulsen}, T. and {Pecoraro}, M. and {Pedrosa}, R. and {Pentik{\"a}inen}, H. and {Pereira}, J. and {Pichon}, B. and {Piersimoni}, A.~M. and {Pineau}, F. -X. and {Plachy}, E. and {Plum}, G. and {Poujoulet}, E. and {Pr{\v{s}}a}, A. and {Pulone}, L. and {Ragaini}, S. and {Rago}, S. and {Rambaux}, N. and {Ramos-Lerate}, M. and {Ranalli}, P. and {Rauw}, G. and {Read}, A. and {Regibo}, S. and {Renk}, F. and {Reyl{\'e}}, C. and {Ribeiro}, R.~A. and {Rimoldini}, L. and {Ripepi}, V. and {Riva}, A. and {Rixon}, G. and {Roelens}, M. and {Romero-G{\'o}mez}, M. and {Rowell}, N. and {Royer}, F. and {Rudolph}, A. and {Ruiz-Dern}, L. and {Sadowski}, G. and {Sagrist{\`a} Sell{\'e}s}, T. and {Sahlmann}, J. and {Salgado}, J. and {Salguero}, E. and {Sarasso}, M. and {Savietto}, H. and {Schnorhk}, A. and {Schultheis}, M. and {Sciacca}, E. and {Segol}, M. and {Segovia}, J.~C. and {Segransan}, D. and {Serpell}, E. and {Shih}, I. -C. and {Smareglia}, R. and {Smart}, R.~L. and {Smith}, C. and {Solano}, E. and {Solitro}, F. and {Sordo}, R. and {Soria Nieto}, S. and {Souchay}, J. and {Spagna}, A. and {Spoto}, F. and {Stampa}, U. and {Steele}, I.~A. and {Steidelm{\"u}ller}, H. and {Stephenson}, C.~A. and {Stoev}, H. and {Suess}, F.~F. and {S{\"u}veges}, M. and {Surdej}, J. and {Szabados}, L. and {Szegedi-Elek}, E. and {Tapiador}, D. and {Taris}, F. and {Tauran}, G. and {Taylor}, M.~B. and {Teixeira}, R. and {Terrett}, D. and {Tingley}, B. and {Trager}, S.~C. and {Turon}, C. and {Ulla}, A. and {Utrilla}, E. and {Valentini}, G. and {van Elteren}, A. and {Van Hemelryck}, E. and {van Leeuwen}, M. and {Varadi}, M. and {Vecchiato}, A. and {Veljanoski}, J. and {Via}, T. and {Vicente}, D. and {Vogt}, S. and {Voss}, H. and {Votruba}, V. and {Voutsinas}, S. and {Walmsley}, G. and {Weiler}, M. and {Weingrill}, K. and {Werner}, D. and {Wevers}, T. and {Whitehead}, G. and {Wyrzykowski}, {\L}. and {Yoldas}, A. and {{\v{Z}}erjal}, M. and {Zucker}, S. and {Zurbach}, C. and {Zwitter}, T. and {Alecu}, A. and {Allen}, M. and {Allende Prieto}, C. and {Amorim}, A. and {Anglada-Escud{\'e}}, G. and {Arsenijevic}, V. and {Azaz}, S. and {Balm}, P. and {Beck}, M. and {Bernstein}, H. -H. and {Bigot}, L. and {Bijaoui}, A. and {Blasco}, C. and {Bonfigli}, M. and {Bono}, G. and {Boudreault}, S. and {Bressan}, A. and {Brown}, S. and {Brunet}, P. -M. and {Bunclark}, P. and {Buonanno}, R. and {Butkevich}, A.~G. and {Carret}, C. and {Carrion}, C. and {Chemin}, L. and {Ch{\'e}reau}, F. and {Corcione}, L. and {Darmigny}, E. and {de Boer}, K.~S. and {de Teodoro}, P. and {de Zeeuw}, P.~T. and {Delle Luche}, C. and {Domingues}, C.~D. and {Dubath}, P. and {Fodor}, F. and {Fr{\'e}zouls}, B. and {Fries}, A. and {Fustes}, D. and {Fyfe}, D. and {Gallardo}, E. and {Gallegos}, J. and {Gardiol}, D. and {Gebran}, M. and {Gomboc}, A. and {G{\'o}mez}, A. and {Grux}, E. and {Gueguen}, A. and {Heyrovsky}, A. and {Hoar}, J. and {Iannicola}, G. and {Isasi Parache}, Y. and {Janotto}, A. -M. and {Joliet}, E. and {Jonckheere}, A. and {Keil}, R. and {Kim}, D. -W. and {Klagyivik}, P. and {Klar}, J. and {Knude}, J. and {Kochukhov}, O. and {Kolka}, I. and {Kos}, J. and {Kutka}, A. and {Lainey}, V. and {LeBouquin}, D. and {Liu}, C. and {Loreggia}, D. and {Makarov}, V.~V. and {Marseille}, M.~G. and {Martayan}, C. and {Martinez-Rubi}, O. and {Massart}, B. and {Meynadier}, F. and {Mignot}, S. and {Munari}, U. and {Nguyen}, A. -T. and {Nordlander}, T. and {Ocvirk}, P. and {O'Flaherty}, K.~S. and {Olias Sanz}, A. and {Ortiz}, P. and {Osorio}, J. and {Oszkiewicz}, D. and {Ouzounis}, A. and {Palmer}, M. and {Park}, P. and {Pasquato}, E. and {Peltzer}, C. and {Peralta}, J. and {P{\'e}turaud}, F. and {Pieniluoma}, T. and {Pigozzi}, E. and {Poels}, J. and {Prat}, G. and {Prod'homme}, T. and {Raison}, F. and {Rebordao}, J.~M. and {Risquez}, D. and {Rocca-Volmerange}, B. and {Rosen}, S. and {Ruiz-Fuertes}, M.~I. and {Russo}, F. and {Sembay}, S. and {Serraller Vizcaino}, I. and {Short}, A. and {Siebert}, A. and {Silva}, H. and {Sinachopoulos}, D. and {Slezak}, E. and {Soffel}, M. and {Sosnowska}, D. and {Strai{\v{z}}ys}, V. and {ter Linden}, M. and {Terrell}, D. and {Theil}, S. and {Tiede}, C. and {Troisi}, L. and {Tsalmantza}, P. and {Tur}, D. and {Vaccari}, M. and {Vachier}, F. and {Valles}, P. and {Van Hamme}, W. and {Veltz}, L. and {Virtanen}, J. and {Wallut}, J. -M. and {Wichmann}, R. and {Wilkinson}, M.~I. and {Ziaeepour}, H. and {Zschocke}, S.},
        title = "{The Gaia mission}",
      journal = {\aap},
         year = 2016,
        month = nov,
       volume = {595},
          eid = {A1},
        pages = {A1},
          doi = {10.1051/0004-6361/201629272},
archivePrefix = {arXiv},
       eprint = {1609.04153},
 primaryClass = {astro-ph.IM},
       adsurl = {https://ui.adsabs.harvard.edu/abs/2016A&A...595A...1G}
}

@ARTICLE{belokurov2018,
       author = {{Belokurov}, V. and {Erkal}, D. and {Evans}, N.~W. and {Koposov}, S.~E. and {Deason}, A.~J.},
        title = "{Co-formation of the disc and the stellar halo}",
      journal = {\mnras},
         year = 2018,
        month = jul,
       volume = {478},
       number = {1},
        pages = {611-619},
          doi = {10.1093/mnras/sty982},
archivePrefix = {arXiv},
       eprint = {1802.03414},
 primaryClass = {astro-ph.GA},
       adsurl = {https://ui.adsabs.harvard.edu/abs/2018MNRAS.478..611B}
}

@ARTICLE{wegg2015,
       author = {{Wegg}, Christopher and {Gerhard}, Ortwin and {Portail}, Matthieu},
        title = "{The structure of the Milky Way's bar outside the bulge}",
      journal = {\mnras},
         year = 2015,
        month = jul,
       volume = {450},
       number = {4},
        pages = {4050-4069},
          doi = {10.1093/mnras/stv745},
archivePrefix = {arXiv},
       eprint = {1504.01401},
 primaryClass = {astro-ph.GA},
       adsurl = {https://ui.adsabs.harvard.edu/abs/2015MNRAS.450.4050W}
}

@ARTICLE{binney2020,
       author = {{Binney}, James},
        title = "{Trapped orbits and solar-neighbourhood kinematics}",
      journal = {\mnras},
         year = 2020,
        month = jun,
       volume = {495},
       number = {1},
        pages = {895-904},
          doi = {10.1093/mnras/staa1103},
archivePrefix = {arXiv},
       eprint = {1912.07023},
 primaryClass = {astro-ph.GA},
       adsurl = {https://ui.adsabs.harvard.edu/abs/2020MNRAS.495..895B}
}

@ARTICLE{Deb98,
       author = {{Debattista}, Victor P. and {Sellwood}, J.~A.},
        title = "{Dynamical Friction and the Distribution of Dark Matter in Barred Galaxies}",
      journal = {\apjl},
         year = 1998,
        month = jan,
       volume = {493},
       number = {1},
        pages = {L5-L8},
          doi = {10.1086/311118},
archivePrefix = {arXiv},
       eprint = {astro-ph/9710039},
 primaryClass = {astro-ph},
       adsurl = {https://ui.adsabs.harvard.edu/abs/1998ApJ...493L...5D}
}

@ARTICLE{My18,
       author = {{Myeong}, G.~C. and {Evans}, N.~W. and {Belokurov}, V. and {Sanders}, J.~L. and {Koposov}, S.~E.},
        title = "{The Milky Way Halo in Action Space}",
      journal = {\apjl},
         year = 2018,
        month = apr,
       volume = {856},
       number = {2},
          eid = {L26},
        pages = {L26},
          doi = {10.3847/2041-8213/aab613},
archivePrefix = {arXiv},
       eprint = {1802.03351},
 primaryClass = {astro-ph.GA},
       adsurl = {https://ui.adsabs.harvard.edu/abs/2018ApJ...856L..26M}
}

@ARTICLE{moreno2015,
       author = {{Moreno}, E. and {Pichardo}, B. and {Schuster}, W.~J.},
        title = "{Resonant trapping in the galactic disc and halo and its relation with moving groups}",
      journal = {\mnras},
         year = 2015,
        month = jul,
       volume = {451},
       number = {1},
        pages = {705-723},
          doi = {10.1093/mnras/stv962},
archivePrefix = {arXiv},
       eprint = {1505.04355},
 primaryClass = {astro-ph.GA},
       adsurl = {https://ui.adsabs.harvard.edu/abs/2015MNRAS.451..705M}
}

@ARTICLE{Po17,
       author = {{Portail}, Matthieu and {Gerhard}, Ortwin and {Wegg}, Christopher and {Ness}, Melissa},
        title = "{Dynamical modelling of the galactic bulge and bar: the Milky Way's pattern speed, stellar and dark matter mass distribution}",
      journal = {\mnras},
         year = 2017,
        month = feb,
       volume = {465},
       number = {2},
        pages = {1621-1644},
          doi = {10.1093/mnras/stw2819},
archivePrefix = {arXiv},
       eprint = {1608.07954},
 primaryClass = {astro-ph.GA},
       adsurl = {https://ui.adsabs.harvard.edu/abs/2017MNRAS.465.1621P}
}

@ARTICLE{trick2021,
       author = {{Trick}, Wilma H. and {Fragkoudi}, Francesca and {Hunt}, Jason A.~S. and {Mackereth}, J. Ted and {White}, Simon D.~M.},
        title = "{Identifying resonances of the Galactic bar in Gaia DR2: I. Clues from action space}",
      journal = {\mnras},
         year = 2021,
        month = jan,
       volume = {500},
       number = {2},
        pages = {2645-2665},
          doi = {10.1093/mnras/staa3317},
archivePrefix = {arXiv},
       eprint = {1906.04786},
 primaryClass = {astro-ph.GA},
       adsurl = {https://ui.adsabs.harvard.edu/abs/2021MNRAS.500.2645T}
}

@ARTICLE{trick2022,
       author = {{Trick}, Wilma H.},
        title = "{Identifying resonances of the Galactic bar in Gaia DR2: II. Clues from angle space}",
      journal = {\mnras},
         year = 2022,
        month = jan,
       volume = {509},
       number = {1},
        pages = {844-865},
          doi = {10.1093/mnras/stab2866},
archivePrefix = {arXiv},
       eprint = {2011.01233},
 primaryClass = {astro-ph.GA},
       adsurl = {https://ui.adsabs.harvard.edu/abs/2022MNRAS.509..844T}
}

@ARTICLE{wheeler2022,
       author = {{Wheeler}, Adam and {Abril-Cabezas}, Irene and {Trick}, Wilma H. and {Fragkoudi}, Francesca and {Ness}, Melissa},
        title = "{Chemodynamical Signatures of Bar Resonances in the Galactic Disk: Current Data and Future Prospects}",
      journal = {\apj},
         year = 2022,
        month = aug,
       volume = {935},
       number = {1},
          eid = {28},
        pages = {28},
          doi = {10.3847/1538-4357/ac7da0},
archivePrefix = {arXiv},
       eprint = {2105.05263},
 primaryClass = {astro-ph.GA},
       adsurl = {https://ui.adsabs.harvard.edu/abs/2022ApJ...935...28W}
}

@ARTICLE{helmi2018,
       author = {{Helmi}, Amina and {Babusiaux}, Carine and {Koppelman}, Helmer H. and {Massari}, Davide and {Veljanoski}, Jovan and {Brown}, Anthony G.~A.},
        title = "{The merger that led to the formation of the Milky Way's inner stellar halo and thick disk}",
      journal = {\nat},
         year = 2018,
        month = oct,
       volume = {563},
       number = {7729},
        pages = {85-88},
          doi = {10.1038/s41586-018-0625-x},
archivePrefix = {arXiv},
       eprint = {1806.06038},
 primaryClass = {astro-ph.GA},
       adsurl = {https://ui.adsabs.harvard.edu/abs/2018Natur.563...85H}
}

@ARTICLE{Pe17,
       author = {{P{\'e}rez-Villegas}, Angeles and {Portail}, Matthieu and {Wegg}, Christopher and {Gerhard}, Ortwin},
        title = "{Revisiting the Tale of Hercules: How Stars Orbiting the Lagrange Points Visit the Sun}",
      journal = {\apjl},
         year = 2017,
        month = may,
       volume = {840},
       number = {1},
          eid = {L2},
        pages = {L2},
          doi = {10.3847/2041-8213/aa6c26},
archivePrefix = {arXiv},
       eprint = {1702.06541},
 primaryClass = {astro-ph.GA},
       adsurl = {https://ui.adsabs.harvard.edu/abs/2017ApJ...840L...2P}
}

@ARTICLE{dillamore2023,
       author = {{Dillamore}, Adam M. and {Belokurov}, Vasily and {Evans}, N. Wyn and {Davies}, Elliot Y.},
        title = "{Stellar halo substructure generated by bar resonances}",
      journal = {\mnras},
         year = 2023,
        month = sep,
       volume = {524},
       number = {3},
        pages = {3596-3608},
          doi = {10.1093/mnras/stad2136},
archivePrefix = {arXiv},
       eprint = {2303.00008},
 primaryClass = {astro-ph.GA},
       adsurl = {https://ui.adsabs.harvard.edu/abs/2023MNRAS.524.3596D}
}

@ARTICLE{schonrich2010,
       author = {{Sch{\"o}nrich}, Ralph and {Binney}, James and {Dehnen}, Walter},
        title = "{Local kinematics and the local standard of rest}",
      journal = {\mnras},
         year = 2010,
        month = apr,
       volume = {403},
       number = {4},
        pages = {1829-1833},
          doi = {10.1111/j.1365-2966.2010.16253.x},
archivePrefix = {arXiv},
       eprint = {0912.3693},
 primaryClass = {astro-ph.GA},
       adsurl = {https://ui.adsabs.harvard.edu/abs/2010MNRAS.403.1829S}
}

@ARTICLE{einasto1965,
       author = {{Einasto}, J.},
        title = "{On the Construction of a Composite Model for the Galaxy and on the Determination of the System of Galactic Parameters}",
      journal = {Trudy Astrofizicheskogo Instituta Alma-Ata},
         year = 1965,
        month = jan,
       volume = {5},
        pages = {87-100},
       adsurl = {https://ui.adsabs.harvard.edu/abs/1965TrAlm...5...87E}
}

@ARTICLE{bland-hawthorn2016,
       author = {{Bland-Hawthorn}, Joss and {Gerhard}, Ortwin},
        title = "{The Galaxy in Context: Structural, Kinematic, and Integrated Properties}",
      journal = {\araa},
         year = 2016,
        month = sep,
       volume = {54},
        pages = {529-596},
          doi = {10.1146/annurev-astro-081915-023441},
archivePrefix = {arXiv},
       eprint = {1602.07702},
 primaryClass = {astro-ph.GA},
       adsurl = {https://ui.adsabs.harvard.edu/abs/2016ARA&A..54..529B}
}

@ARTICLE{mcmillan17,
       author = {{McMillan}, Paul J.},
        title = "{The mass distribution and gravitational potential of the Milky Way}",
      journal = {\mnras},
         year = 2017,
        month = feb,
       volume = {465},
       number = {1},
        pages = {76-94},
          doi = {10.1093/mnras/stw2759},
archivePrefix = {arXiv},
       eprint = {1608.00971},
 primaryClass = {astro-ph.GA},
       adsurl = {https://ui.adsabs.harvard.edu/abs/2017MNRAS.465...76M}
}

@ARTICLE{gala,
       author = {{Price-Whelan}, Adrian M.},
        title = "{Gala: A Python package for galactic dynamics}",
      journal = {The Journal of Open Source Software},
         year = 2017,
        month = oct,
       volume = {2},
          eid = {388},
        pages = {388},
          doi = {10.21105/joss.00388},
       adsurl = {https://ui.adsabs.harvard.edu/abs/2017JOSS....2..388P}
}

@ARTICLE{chirikov1979,
       author = {{Chirikov}, Boris V.},
        title = "{A universal instability of many-dimensional oscillator systems}",
      journal = {\physrep},
         year = 1979,
        month = may,
       volume = {52},
       number = {5},
        pages = {263-379},
          doi = {10.1016/0370-1573(79)90023-1},
       adsurl = {https://ui.adsabs.harvard.edu/abs/1979PhR....52..263C}
}

@ARTICLE{antoja2008,
       author = {{Antoja}, T. and {Figueras}, F. and {Fern{\'a}ndez}, D. and {Torra}, J.},
        title = "{Origin and evolution of moving groups. I. Characterization in the observational kinematic-age-metallicity space}",
      journal = {\aap},
         year = 2008,
        month = oct,
       volume = {490},
       number = {1},
        pages = {135-150},
          doi = {10.1051/0004-6361:200809519},
archivePrefix = {arXiv},
       eprint = {0809.0511},
 primaryClass = {astro-ph},
       adsurl = {https://ui.adsabs.harvard.edu/abs/2008A&A...490..135A}
}

@ARTICLE{chiba2021_treering,
       author = {{Chiba}, Rimpei and {Sch{\"o}nrich}, Ralph},
        title = "{Tree-ring structure of Galactic bar resonance}",
      journal = {\mnras},
         year = 2021,
        month = aug,
       volume = {505},
       number = {2},
        pages = {2412-2426},
          doi = {10.1093/mnras/stab1094},
archivePrefix = {arXiv},
       eprint = {2102.08388},
 primaryClass = {astro-ph.GA},
       adsurl = {https://ui.adsabs.harvard.edu/abs/2021MNRAS.505.2412C}
}

@ARTICLE{zhang24,
       author = {{Zhang}, Hanyuan and {Belokurov}, Vasily and {Evans}, N. Wyn and {Kane}, Sarah G. and {Sanders}, Jason L.},
        title = "{Kinematics and dynamics of the Galactic bar revealed by Gaia long-period variables}",
      journal = {\mnras},
         year = 2024,
        month = sep,
       volume = {533},
       number = {3},
        pages = {3395-3414},
          doi = {10.1093/mnras/stae2023},
archivePrefix = {arXiv},
       eprint = {2406.06678},
 primaryClass = {astro-ph.GA},
       adsurl = {https://ui.adsabs.harvard.edu/abs/2024MNRAS.533.3395Z}
}

@ARTICLE{hunter2024,
       author = {{Hunter}, Glen H. and {Sormani}, Mattia C. and {Beckmann}, Jan P. and {Vasiliev}, Eugene and {Glover}, Simon C.~O. and {Klessen}, Ralf S. and {Soler}, Juan D. and {Brucy}, No{\'e} and {Girichidis}, Philipp and {G{\"o}ller}, Junia and {Ohlin}, Loke and {Tress}, Robin and {Molinari}, Sergio and {Gerhard}, Ortwin and {Benedettini}, Milena and {Smith}, Rowan and {Hennebelle}, Patrick and {Testi}, Leonardo},
        title = "{Testing kinematic distances under a realistic Galactic potential: Investigating systematic errors in the kinematic distance method arising from a non-axisymmetric potential}",
      journal = {\aap},
         year = 2024,
        month = dec,
       volume = {692},
          eid = {A216},
        pages = {A216},
          doi = {10.1051/0004-6361/202450000},
archivePrefix = {arXiv},
       eprint = {2403.18000},
 primaryClass = {astro-ph.GA},
       adsurl = {https://ui.adsabs.harvard.edu/abs/2024A&A...692A.216H}
}

@ARTICLE{eilers2019,
       author = {{Eilers}, Anna-Christina and {Hogg}, David W. and {Rix}, Hans-Walter and {Ness}, Melissa K.},
        title = "{The Circular Velocity Curve of the Milky Way from 5 to 25 kpc}",
      journal = {\apj},
         year = 2019,
        month = jan,
       volume = {871},
       number = {1},
          eid = {120},
        pages = {120},
          doi = {10.3847/1538-4357/aaf648},
archivePrefix = {arXiv},
       eprint = {1810.09466},
 primaryClass = {astro-ph.GA},
       adsurl = {https://ui.adsabs.harvard.edu/abs/2019ApJ...871..120E}
}

@ARTICLE{malhan2019,
       author = {{Malhan}, Khyati and {Ibata}, Rodrigo A.},
        title = "{Constraining the Milky Way halo potential with the GD-1 stellar stream}",
      journal = {\mnras},
         year = 2019,
        month = jul,
       volume = {486},
       number = {3},
        pages = {2995-3005},
          doi = {10.1093/mnras/stz1035},
archivePrefix = {arXiv},
       eprint = {1807.05994},
 primaryClass = {astro-ph.GA},
       adsurl = {https://ui.adsabs.harvard.edu/abs/2019MNRAS.486.2995M}
}

@ARTICLE{dillamore2024,
       author = {{Dillamore}, Adam M. and {Belokurov}, Vasily and {Evans}, N. Wyn},
        title = "{Radial halo substructure in harmony with the Galactic bar}",
      journal = {\mnras},
         year = 2024,
        month = aug,
       volume = {532},
       number = {4},
        pages = {4389-4407},
          doi = {10.1093/mnras/stae1789},
archivePrefix = {arXiv},
       eprint = {2402.14907},
 primaryClass = {astro-ph.GA},
       adsurl = {https://ui.adsabs.harvard.edu/abs/2024MNRAS.532.4389D}
}

@ARTICLE{sanders2024,
       author = {{Sanders}, Jason L. and {Kawata}, Daisuke and {Matsunaga}, Noriyuki and {Sormani}, Mattia C. and {Smith}, Leigh C. and {Minniti}, Dante and {Gerhard}, Ortwin},
        title = "{The epoch of the Milky Way's bar formation: dynamical modelling of Mira variables in the nuclear stellar disc}",
      journal = {\mnras},
         year = 2024,
        month = may,
       volume = {530},
       number = {3},
        pages = {2972-2993},
          doi = {10.1093/mnras/stae711},
archivePrefix = {arXiv},
       eprint = {2311.00035},
 primaryClass = {astro-ph.GA},
       adsurl = {https://ui.adsabs.harvard.edu/abs/2024MNRAS.530.2972S}
}

@ARTICLE{hunt2019,
       author = {{Hunt}, Jason A.~S. and {Bub}, Mathew W. and {Bovy}, Jo and {Mackereth}, J. Ted and {Trick}, Wilma H. and {Kawata}, Daisuke},
        title = "{Signatures of resonance and phase mixing in the Galactic disc}",
      journal = {\mnras},
         year = 2019,
        month = nov,
       volume = {490},
       number = {1},
        pages = {1026-1043},
          doi = {10.1093/mnras/stz2667},
archivePrefix = {arXiv},
       eprint = {1904.10968},
 primaryClass = {astro-ph.GA},
       adsurl = {https://ui.adsabs.harvard.edu/abs/2019MNRAS.490.1026H}
}

@ARTICLE{horta2024,
       author = {{Horta}, Danny and {Petersen}, Michael S. and {Pe{\~n}arrubia}, Jorge},
        title = "{Disentangling the Galaxy's Gordian knot: evidence from APOGEE{\textendash}Gaia for a knotted and slower bar in the Milky Way}",
      journal = {\mnras},
         year = 2025,
        month = apr,
       volume = {538},
       number = {2},
        pages = {998-1018},
          doi = {10.1093/mnras/staf348},
archivePrefix = {arXiv},
       eprint = {2402.07986},
 primaryClass = {astro-ph.GA},
       adsurl = {https://ui.adsabs.harvard.edu/abs/2025MNRAS.538..998H}
}

@ARTICLE{watkins2019,
       author = {{Watkins}, Laura L. and {van der Marel}, Roeland P. and {Sohn}, Sangmo Tony and {Evans}, N. Wyn},
        title = "{Evidence for an Intermediate-mass Milky Way from Gaia DR2 Halo Globular Cluster Motions}",
      journal = {\apj},
         year = 2019,
        month = mar,
       volume = {873},
       number = {2},
          eid = {118},
        pages = {118},
          doi = {10.3847/1538-4357/ab089f},
archivePrefix = {arXiv},
       eprint = {1804.11348},
 primaryClass = {astro-ph.GA},
       adsurl = {https://ui.adsabs.harvard.edu/abs/2019ApJ...873..118W}
}

@ARTICLE{kupper2015,
       author = {{K{\"u}pper}, Andreas H.~W. and {Balbinot}, Eduardo and {Bonaca}, Ana and {Johnston}, Kathryn V. and {Hogg}, David W. and {Kroupa}, Pavel and {Santiago}, Basilio X.},
        title = "{Globular Cluster Streams as Galactic High-Precision Scales{\textemdash}the Poster Child Palomar 5}",
      journal = {\apj},
         year = 2015,
        month = apr,
       volume = {803},
       number = {2},
          eid = {80},
        pages = {80},
          doi = {10.1088/0004-637X/803/2/80},
archivePrefix = {arXiv},
       eprint = {1502.02658},
 primaryClass = {astro-ph.GA},
       adsurl = {https://ui.adsabs.harvard.edu/abs/2015ApJ...803...80K}
}

@ARTICLE{monari19,
       author = {{Monari}, G. and {Famaey}, B. and {Siebert}, A. and {Wegg}, C. and {Gerhard}, O.},
        title = "{Signatures of the resonances of a large Galactic bar in local velocity space}",
      journal = {\aap},
         year = 2019,
        month = jun,
       volume = {626},
          eid = {A41},
        pages = {A41},
          doi = {10.1051/0004-6361/201834820},
archivePrefix = {arXiv},
       eprint = {1812.04151},
 primaryClass = {astro-ph.GA},
       adsurl = {https://ui.adsabs.harvard.edu/abs/2019A&A...626A..41M}
}

@ARTICLE{ramos2018,
       author = {{Ramos}, P. and {Antoja}, T. and {Figueras}, F.},
        title = "{Riding the kinematic waves in the Milky Way disk with Gaia}",
      journal = {\aap},
         year = 2018,
        month = nov,
       volume = {619},
          eid = {A72},
        pages = {A72},
          doi = {10.1051/0004-6361/201833494},
archivePrefix = {arXiv},
       eprint = {1805.09790},
 primaryClass = {astro-ph.GA},
       adsurl = {https://ui.adsabs.harvard.edu/abs/2018A&A...619A..72R}
}

@ARTICLE{hunt2018,
       author = {{Hunt}, Jason A.~S. and {Hong}, Jack and {Bovy}, Jo and {Kawata}, Daisuke and {Grand}, Robert J.~J.},
        title = "{Transient spiral structure and the disc velocity substructure in Gaia DR2}",
      journal = {\mnras},
         year = 2018,
        month = dec,
       volume = {481},
       number = {3},
        pages = {3794-3803},
          doi = {10.1093/mnras/sty2532},
archivePrefix = {arXiv},
       eprint = {1806.02832},
 primaryClass = {astro-ph.GA},
       adsurl = {https://ui.adsabs.harvard.edu/abs/2018MNRAS.481.3794H}
}

@ARTICLE{bovy2019,
       author = {{Bovy}, Jo and {Leung}, Henry W. and {Hunt}, Jason A.~S. and {Mackereth}, J. Ted and {Garc{\'\i}a-Hern{\'a}ndez}, Domingo A. and {Roman-Lopes}, Alexandre},
        title = "{Life in the fast lane: a direct view of the dynamics, formation, and evolution of the Milky Way's bar}",
      journal = {\mnras},
         year = 2019,
        month = dec,
       volume = {490},
       number = {4},
        pages = {4740-4747},
          doi = {10.1093/mnras/stz2891},
archivePrefix = {arXiv},
       eprint = {1905.11404},
 primaryClass = {astro-ph.GA},
       adsurl = {https://ui.adsabs.harvard.edu/abs/2019MNRAS.490.4740B}
}

@ARTICLE{leung2023,
       author = {{Leung}, Henry W. and {Bovy}, Jo and {Mackereth}, J. Ted and {Hunt}, Jason A.~S. and {Lane}, Richard R. and {Wilson}, John C.},
        title = "{A measurement of the distance to the Galactic centre using the kinematics of bar stars}",
      journal = {\mnras},
         year = 2023,
        month = feb,
       volume = {519},
       number = {1},
        pages = {948-960},
          doi = {10.1093/mnras/stac3529},
archivePrefix = {arXiv},
       eprint = {2204.12551},
 primaryClass = {astro-ph.GA},
       adsurl = {https://ui.adsabs.harvard.edu/abs/2023MNRAS.519..948L}
}

@ARTICLE{gravity2021,
       author = {{GRAVITY Collaboration} and {Abuter}, R. and {Amorim}, A. and {Baub{\"o}ck}, M. and {Berger}, J.~P. and {Bonnet}, H. and {Brandner}, W. and {Cl{\'e}net}, Y. and {Davies}, R. and {de Zeeuw}, P.~T. and {Dexter}, J. and {Dallilar}, Y. and {Drescher}, A. and {Eckart}, A. and {Eisenhauer}, F. and {F{\"o}rster Schreiber}, N.~M. and {Garcia}, P. and {Gao}, F. and {Gendron}, E. and {Genzel}, R. and {Gillessen}, S. and {Habibi}, M. and {Haubois}, X. and {Hei{\ss}el}, G. and {Henning}, T. and {Hippler}, S. and {Horrobin}, M. and {Jim{\'e}nez-Rosales}, A. and {Jochum}, L. and {Jocou}, L. and {Kaufer}, A. and {Kervella}, P. and {Lacour}, S. and {Lapeyr{\`e}re}, V. and {Le Bouquin}, J. -B. and {L{\'e}na}, P. and {Lutz}, D. and {Nowak}, M. and {Ott}, T. and {Paumard}, T. and {Perraut}, K. and {Perrin}, G. and {Pfuhl}, O. and {Rabien}, S. and {Rodr{\'\i}guez-Coira}, G. and {Shangguan}, J. and {Shimizu}, T. and {Scheithauer}, S. and {Stadler}, J. and {Straub}, O. and {Straubmeier}, C. and {Sturm}, E. and {Tacconi}, L.~J. and {Vincent}, F. and {von Fellenberg}, S. and {Waisberg}, I. and {Widmann}, F. and {Wieprecht}, E. and {Wiezorrek}, E. and {Woillez}, J. and {Yazici}, S. and {Young}, A. and {Zins}, G.},
        title = "{Improved GRAVITY astrometric accuracy from modeling optical aberrations}",
      journal = {\aap},
         year = 2021,
        month = mar,
       volume = {647},
          eid = {A59},
        pages = {A59},
          doi = {10.1051/0004-6361/202040208},
archivePrefix = {arXiv},
       eprint = {2101.12098},
 primaryClass = {astro-ph.GA},
       adsurl = {https://ui.adsabs.harvard.edu/abs/2021A&A...647A..59G}
}

@ARTICLE{li2022,
       author = {{Li}, Zhi and {Shen}, Juntai and {Gerhard}, Ortwin and {Clarke}, Jonathan P.},
        title = "{Gas Dynamics in the Galaxy: Total Mass Distribution and the Bar Pattern Speed}",
      journal = {\apj},
         year = 2022,
        month = jan,
       volume = {925},
       number = {1},
          eid = {71},
        pages = {71},
          doi = {10.3847/1538-4357/ac3823},
archivePrefix = {arXiv},
       eprint = {2103.10342},
 primaryClass = {astro-ph.GA},
       adsurl = {https://ui.adsabs.harvard.edu/abs/2022ApJ...925...71L}
}

@ARTICLE{zhang25,
       author = {{Zhang}, HanYuan and {Belokurov}, Vasily and {Evans}, N. Wyn and {Sanders}, Jason L. and {Lu}, Yuxi(Lucy) and {Cao}, Chengye and {Myeong}, GyuChul and {Dillamore}, Adam M. and {Kane}, Sarah G. and {Li}, Zhao-Yu},
        title = "{Observational Constraints of Radial Migration in the Galactic Disk Driven by the Slowing Bar}",
      journal = {\apjl},
         year = 2025,
        month = apr,
       volume = {983},
       number = {1},
          eid = {L10},
        pages = {L10},
          doi = {10.3847/2041-8213/adc261},
archivePrefix = {arXiv},
       eprint = {2502.02642},
 primaryClass = {astro-ph.GA},
       adsurl = {https://ui.adsabs.harvard.edu/abs/2025ApJ...983L..10Z}
}

@ARTICLE{dillamore2025,
       author = {{Dillamore}, Adam M. and {Sanders}, Jason L. and {Belokurov}, Vasily and {Zhang}, Hanyuan},
        title = "{Dynamical streams in the local stellar halo}",
      journal = {\mnras},
         year = 2025,
        month = jul,
       volume = {541},
       number = {1},
        pages = {214-233},
          doi = {10.1093/mnras/staf965},
archivePrefix = {arXiv},
       eprint = {2503.02926},
 primaryClass = {astro-ph.GA},
       adsurl = {https://scixplorer.org/abs/2025MNRAS.541..214D}
}

@ARTICLE{huntvasiliev,
       author = {{Hunt}, Jason A.~S. and {Vasiliev}, Eugene},
        title = "{Milky Way dynamics in light of Gaia}",
      journal = {\nar},
         year = 2025,
        month = jun,
       volume = {100},
          eid = {101721},
        pages = {101721},
          doi = {10.1016/j.newar.2024.101721},
archivePrefix = {arXiv},
       eprint = {2501.04075},
 primaryClass = {astro-ph.GA},
       adsurl = {https://scixplorer.org/abs/2025NewAR.10001721H}
}

@ARTICLE{vasiliev2021,
       author = {{Vasiliev}, Eugene and {Baumgardt}, Holger},
        title = "{Gaia EDR3 view on galactic globular clusters}",
      journal = {\mnras},
         year = 2021,
        month = aug,
       volume = {505},
       number = {4},
        pages = {5978-6002},
          doi = {10.1093/mnras/stab1475},
archivePrefix = {arXiv},
       eprint = {2102.09568},
 primaryClass = {astro-ph.GA},
       adsurl = {https://scixplorer.org/abs/2021MNRAS.505.5978V}
}

@ARTICLE{archer2026,
       author = {{Archer}, Alice and {Dillamore}, Adam and {Zhang}, Hanyuan and {Belokurov}, Vasily},
        title = "{Twisted resonant orbits: Quantifying the deceleration of the Galactic bar}",
      journal = {arXiv e-prints},
         year = 2026,
        month = nov,
          eid = {arXiv:2611.25039},
        pages = {arXiv:2611.25039},
          doi = {10.48550/arXiv.2611.25039},
archivePrefix = {arXiv},
       eprint = {2611.25039},
 primaryClass = {astro-ph.GA},
       adsurl = {https://scixplorer.org/abs/2026arXiv261125039A}
}

@ARTICLE{gravity2022,
       author = {{GRAVITY Collaboration} and {Abuter}, R. and {Aimar}, N. and {Amorim}, A. and {Ball}, J. and {Baub{\"o}ck}, M. and {Berger}, J.~P. and {Bonnet}, H. and {Bourdarot}, G. and {Brandner}, W. and et al.},
        title = "{Mass distribution in the Galactic Center based on interferometric astrometry of multiple stellar orbits}",
      journal = {\aap},
         year = 2022,
        month = jan,
       volume = {657},
          eid = {L12},
        pages = {L12},
          doi = {10.1051/0004-6361/202142465},
archivePrefix = {arXiv},
       eprint = {2112.07478},
 primaryClass = {astro-ph.GA},
       adsurl = {https://scixplorer.org/abs/2022A&A...657L..12G}
}

@ARTICLE{reid2020,
       author = {{Reid}, M.~J. and {Brunthaler}, A.},
        title = "{The Proper Motion of Sagittarius A*. III. The Case for a Supermassive Black Hole}",
      journal = {\apj},
         year = 2020,
        month = mar,
       volume = {892},
       number = {1},
          eid = {39},
        pages = {39},
          doi = {10.3847/1538-4357/ab76cd},
archivePrefix = {arXiv},
       eprint = {2001.04386},
 primaryClass = {astro-ph.GA},
       adsurl = {https://scixplorer.org/abs/2020ApJ...892...39R}
}

@ARTICLE{merrow2024,
       author = {{Merrow}, Alex and {Grand}, Robert J.~J. and {Fragkoudi}, Francesca and {Martig}, Marie},
        title = "{Did the Gaia Enceladus/Sausage merger form the Milky Way's bar?}",
      journal = {\mnras},
         year = 2024,
        month = jun,
       volume = {531},
       number = {1},
        pages = {1520-1533},
          doi = {10.1093/mnras/stae1250},
archivePrefix = {arXiv},
       eprint = {2312.02318},
 primaryClass = {astro-ph.GA},
       adsurl = {https://scixplorer.org/abs/2024MNRAS.531.1520M}
}

@ARTICLE{tomlinson2026,
       author = {{Tomlinson}, Thomas and {Fragkoudi}, Francesca and {Carrillo}, Andreia and {Fattahi}, Azadeh and {Gherghinescu}, Paula and {Deason}, Alis and {Pakmor}, R{\"u}diger and {Grand}, Robert J.~J. and {G{\'o}mez}, Facundo A. and {van de Voort}, Freeke and et al.},
        title = "{Stirring things up: Bar-induced substructures in the stellar halo of a cosmological Milky Way analogue}",
      journal = {\mnras},
         year = 2026,
        month = jun,
       volume = {549},
       number = {1},
          eid = {stag841},
        pages = {stag841},
          doi = {10.1093/mnras/stag841},
archivePrefix = {arXiv},
       eprint = {2601.14409},
 primaryClass = {astro-ph.GA},
       adsurl = {https://scixplorer.org/abs/2026MNRAS.549ag841T}
}

@ARTICLE{jiao2023,
       author = {{Jiao}, Yongjun and {Hammer}, Fran{\c{c}}ois and {Wang}, Haifeng and {Wang}, Jianling and {Amram}, Philippe and {Chemin}, Laurent and {Yang}, Yanbin},
        title = "{Detection of the Keplerian decline in the Milky Way rotation curve}",
      journal = {\aap},
         year = 2023,
        month = oct,
       volume = {678},
          eid = {A208},
        pages = {A208},
          doi = {10.1051/0004-6361/202347513},
archivePrefix = {arXiv},
       eprint = {2309.00048},
 primaryClass = {astro-ph.GA},
       adsurl = {https://scixplorer.org/abs/2023A&A...678A.208J}
}

@ARTICLE{ou2024,
       author = {{Ou}, Xiaowei and {Eilers}, Anna-Christina and {Necib}, Lina and {Frebel}, Anna},
        title = "{The dark matter profile of the Milky Way inferred from its circular velocity curve}",
      journal = {\mnras},
         year = 2024,
        month = feb,
       volume = {528},
       number = {1},
        pages = {693-710},
          doi = {10.1093/mnras/stae034},
archivePrefix = {arXiv},
       eprint = {2303.12838},
 primaryClass = {astro-ph.GA},
       adsurl = {https://scixplorer.org/abs/2024MNRAS.528..693O}
}

@ARTICLE{kushniruk2017,
       author = {{Kushniruk}, I. and {Schirmer}, T. and {Bensby}, T.},
        title = "{Kinematic structures of the solar neighbourhood revealed by Gaia DR1/TGAS and RAVE}",
      journal = {\aap},
         year = 2017,
        month = dec,
       volume = {608},
          eid = {A73},
        pages = {A73},
          doi = {10.1051/0004-6361/201731147},
archivePrefix = {arXiv},
       eprint = {1709.06905},
 primaryClass = {astro-ph.GA},
       adsurl = {https://scixplorer.org/abs/2017A&A...608A..73K}
}

@ARTICLE{malhan2024,
       author = {{Malhan}, Khyati and {Rix}, Hans-Walter},
        title = "{Shiva and Shakti: Presumed Proto-Galactic Fragments in the Inner Milky Way}",
      journal = {\apj},
         year = 2024,
        month = apr,
       volume = {964},
       number = {2},
          eid = {104},
        pages = {104},
          doi = {10.3847/1538-4357/ad1885},
archivePrefix = {arXiv},
       eprint = {2403.13051},
 primaryClass = {astro-ph.GA},
       adsurl = {https://scixplorer.org/abs/2024ApJ...964..104M}
}

@ARTICLE{kawata2021,
       author = {{Kawata}, Daisuke and {Baba}, Junichi and {Hunt}, Jason A.~S. and {Sch{\"o}nrich}, Ralph and {Ciuc{\u{a}}}, Ioana and {Friske}, Jennifer and {Seabroke}, George and {Cropper}, Mark},
        title = "{Galactic bar resonances inferred from kinematically hot stars in Gaia EDR3}",
      journal = {\mnras},
         year = 2021,
        month = nov,
       volume = {508},
       number = {1},
        pages = {728-736},
          doi = {10.1093/mnras/stab2582},
archivePrefix = {arXiv},
       eprint = {2012.05890},
 primaryClass = {astro-ph.GA},
       adsurl = {https://scixplorer.org/abs/2021MNRAS.508..728K}
}

@ARTICLE{gaiadr4,
       author = {{Gaia Collaboration} and {Brown}, A.~G.~A. and {Vallenari}, A. and {Sahlmann}, J. and {de Bruijne}, J.~H.~J. and {Prusti}, T. and {Arenou}, F. and {Babusiaux}, C. and {Bakker}, J. and {Barbier}, A. and et al.},
        title = "{Gaia Data Release 4. Content and Properties}",
      journal = {arXiv e-prints},
         year = 2026,
        month = dec,
          eid = {arXiv:2612.06191},
        pages = {arXiv:2612.06191},
          doi = {10.48550/arXiv.2612.06191},
archivePrefix = {arXiv},
       eprint = {2612.06191},
 primaryClass = {astro-ph.IM},
       adsurl = {https://scixplorer.org/abs/2026arXiv261206191G}
}

@ARTICLE{gaiadr4_rvs,
       author = {{Sartoretti}, P. and {Blomme}, R. and {Guerrier}, A. and {Katz}, D. and {Panuzzo}, P. and {Seabroke}, G.~M. and {Benson}, K. and {Fr{\'e}mat}, Y. and {Lobel}, A. and {Haigron}, R. and et al.},
        title = "{Gaia Data Release 4. Derivation and publication of the RVS data products}",
      journal = {arXiv e-prints},
         year = 2026,
        month = dec,
          eid = {arXiv:2612.05093},
        pages = {arXiv:2612.05093},
          doi = {10.48550/arXiv.2612.05093},
archivePrefix = {arXiv},
       eprint = {2612.05093},
 primaryClass = {astro-ph.GA},
       adsurl = {https://scixplorer.org/abs/2026arXiv261205093S}
}

@dataset{ji2026,
  author       = {Ji, Alexander and
                  Chandra, Vedant and
                  Andales, Hillary Diane and
                  Casey, Andrew and
                  McKinnon, Kevin and
                  Ardern-Arentsen, Anke and
                  Arseneau, Stefan and
                  Barry, Megan and
                  Beyer, Alexa and
                  Kane, Sarah G. and
                  Limberg, Guilherme and
                  McKenzie, Madeleine and
                  Medan, Ilija and
                  Price-Whelan, Adrian and
                  Rix, Hans-Walter and
                  Smith, Peter and
                  Stassun, Keivan and
                  Way, Zachary},
  title        = {All The Stars: Transferring SDSS-V Stellar
                   Parameters and Chemical Abundances to Gaia DR4 XP
                   Spectra
                  },
  month        = dec,
  year         = 2026,
  publisher    = {Zenodo},
  version      = {v0.6A},
  doi          = {10.5281/zenodo.25065851},
  url          = {https://doi.org/10.5281/zenodo.25065851},
}

@ARTICLE{zhu2026,
       author = {{Zhu}, Hai and {Shen}, Juntai and {Guo}, Rui and {Simion}, Iulia T. and {Xue}, Xiang-Xiang and {Belokurov}, Vasily},
        title = "{Radial chevrons in the Milky Way: not driven by mergers or bar resonance alone}",
      journal = {arXiv e-prints},
         year = 2026,
        month = dec,
          eid = {arXiv:2612.13698},
        pages = {arXiv:2612.13698},
archivePrefix = {arXiv},
       eprint = {2612.13698},
 primaryClass = {astro-ph.GA},
       adsurl = {https://scixplorer.org/abs/2026arXiv261213698Z}
}

@ARTICLE{reino2021,
       author = {{Reino}, Stella and {Rossi}, Elena M. and {Sanderson}, Robyn E. and {Sellentin}, Elena and {Helmi}, Amina and {Koppelman}, Helmer H. and {Sharma}, Sanjib},
        title = "{Galactic potential constraints from clustering in action space of combined stellar stream data}",
      journal = {\mnras},
         year = 2021,
        month = apr,
       volume = {502},
       number = {3},
        pages = {4170-4193},
          doi = {10.1093/mnras/stab304},
archivePrefix = {arXiv},
       eprint = {2007.00356},
 primaryClass = {astro-ph.GA},
       adsurl = {https://scixplorer.org/abs/2021MNRAS.502.4170R}
}

@ARTICLE{metropolis1953,
       author = {{Metropolis}, Nicholas and {Rosenbluth}, Arianna W. and {Rosenbluth}, Marshall N. and {Teller}, Augusta H. and {Teller}, Edward},
        title = "{Equation of State Calculations by Fast Computing Machines}",
      journal = {\jcp},
         year = 1953,
        month = jun,
       volume = {21},
       number = {6},
        pages = {1087-1092},
          doi = {10.1063/1.1699114},
       adsurl = {https://scixplorer.org/abs/1953JChPh..21.1087M}
}

@ARTICLE{koposov2023,
       author = {{Koposov}, Sergey E. and {Erkal}, Denis and {Li}, Ting S. and {Da Costa}, Gary S. and {Cullinane}, Lara R. and {Ji}, Alexander P. and {Kuehn}, Kyler and {Lewis}, Geraint F. and {Pace}, Andrew B. and {Shipp}, Nora and et al.},
        title = "{S $^{5}$: Probing the Milky Way and Magellanic Clouds potentials with the 6D map of the Orphan-Chenab stream}",
      journal = {\mnras},
         year = 2023,
        month = jun,
       volume = {521},
       number = {4},
        pages = {4936-4962},
          doi = {10.1093/mnras/stad551},
archivePrefix = {arXiv},
       eprint = {2211.04495},
 primaryClass = {astro-ph.GA},
       adsurl = {https://scixplorer.org/abs/2023MNRAS.521.4936K}
}

@ARTICLE{gravity2018,
       author = {{GRAVITY Collaboration} and {Abuter}, R. and {Amorim}, A. and {Anugu}, N. and {Baub{\"o}ck}, M. and {Benisty}, M. and {Berger}, J.~P. and {Blind}, N. and {Bonnet}, H. and {Brandner}, W. and et al.},
        title = "{Detection of the gravitational redshift in the orbit of the star S2 near the Galactic centre massive black hole}",
      journal = {\aap},
         year = 2018,
        month = jul,
       volume = {615},
          eid = {L15},
        pages = {L15},
          doi = {10.1051/0004-6361/201833718},
archivePrefix = {arXiv},
       eprint = {1807.09409},
 primaryClass = {astro-ph.GA},
       adsurl = {https://scixplorer.org/abs/2018A&A...615L..15G}
}

@ARTICLE{jimenez-arranz2026,
       author = {{Jim{\'e}nez-Arranz}, {\'O}. and {Sch{\"o}lch}, M. and {Khanna}, S. and {Chemin}, L. and {Romero-G{\'o}mez}, M. and {Hunt}, J.~A.~S. and {Drimmel}, R. and {Poggio}, E. and {Hobbs}, D. and {McMillan}, P.~J. and et al.},
        title = "{From Gaia to GaiaNIR: II. A new view of the Milky Way bar}",
      journal = {\mnras},
         year = 2026,
        month = dec,
          doi = {10.1093/mnras/stag2301},
       volume = {stag2301},
archivePrefix = {arXiv},
       eprint = {2604.18329},
 primaryClass = {astro-ph.GA},
       adsurl = {https://scixplorer.org/abs/2026MNRAS.tmp.2134J}
}

@ARTICLE{navarro2004,
       author = {{Navarro}, J.~F. and {Hayashi}, E. and {Power}, C. and {Jenkins}, A.~R. and {Frenk}, C.~S. and {White}, S.~D.~M. and {Springel}, V. and {Stadel}, J. and {Quinn}, T.~R.},
        title = "{The inner structure of {\ensuremath{\Lambda}}CDM haloes - III. Universality and asymptotic slopes}",
      journal = {\mnras},
         year = 2004,
        month = apr,
       volume = {349},
       number = {3},
        pages = {1039-1051},
          doi = {10.1111/j.1365-2966.2004.07586.x},
archivePrefix = {arXiv},
       eprint = {astro-ph/0311231},
 primaryClass = {astro-ph},
       adsurl = {https://scixplorer.org/abs/2004MNRAS.349.1039N}
}

@ARTICLE{gao2008,
       author = {{Gao}, Liang and {Navarro}, Julio F. and {Cole}, Shaun and {Frenk}, Carlos S. and {White}, Simon D.~M. and {Springel}, Volker and {Jenkins}, Adrian and {Neto}, Angelo F.},
        title = "{The redshift dependence of the structure of massive {\ensuremath{\Lambda}} cold dark matter haloes}",
      journal = {\mnras},
         year = 2008,
        month = jun,
       volume = {387},
       number = {2},
        pages = {536-544},
          doi = {10.1111/j.1365-2966.2008.13277.x},
archivePrefix = {arXiv},
       eprint = {0711.0746},
 primaryClass = {astro-ph},
       adsurl = {https://scixplorer.org/abs/2008MNRAS.387..536G}
}

@ARTICLE{haywood2024,
       author = {{Haywood}, Misha and {Khoperskov}, Sergey and {Cerqui}, Valeria and {Di Matteo}, Paola and {Katz}, David and {Snaith}, Owain},
        title = "{Timing the Milky Way bar formation and the accompanying radial migration episode}",
      journal = {\aap},
         year = 2024,
        month = oct,
       volume = {690},
          eid = {A147},
        pages = {A147},
          doi = {10.1051/0004-6361/202348767},
archivePrefix = {arXiv},
       eprint = {2403.08963},
 primaryClass = {astro-ph.GA},
       adsurl = {https://scixplorer.org/abs/2024A&A...690A.147H}
}

@ARTICLE{gherghinescu2026,
       author = {{Gherghinescu}, Paula and {Fragkoudi}, Francesca and {Deason}, Alis},
        title = "{Bar-halo interaction: the role of orbital anisotropy}",
      journal = {arXiv e-prints},
         year = 2026,
        month = may,
          eid = {arXiv:2605.26225},
        pages = {arXiv:2605.26225},
          doi = {10.48550/arXiv.2605.26225},
archivePrefix = {arXiv},
       eprint = {2605.26225},
 primaryClass = {astro-ph.GA},
       adsurl = {https://scixplorer.org/abs/2026arXiv260526225G}
}

@ARTICLE{Huntbovy2018,
       author = {{Hunt}, Jason A.~S. and {Bovy}, Jo},
        title = "{The 4:1 outer Lindblad resonance of a long-slow bar as an explanation for the Hercules stream}",
      journal = {\mnras},
         year = 2018,
        month = jul,
       volume = {477},
       number = {3},
        pages = {3945-3953},
          doi = {10.1093/mnras/sty921},
archivePrefix = {arXiv},
       eprint = {1803.02358},
 primaryClass = {astro-ph.GA},
       adsurl = {https://scixplorer.org/abs/2018MNRAS.477.3945H}
}

@ARTICLE{hunt2017,
       author = {{Hunt}, Jason A.~S. and {Kawata}, Daisuke and {Monari}, Giacomo and {Grand}, Robert J.~J. and {Famaey}, Benoit and {Siebert}, Arnaud},
        title = "{Stars with fast Galactic rotation observed in Gaia TGAS: a signature driven by the Perseus arm?}",
      journal = {\mnras},
         year = 2017,
        month = may,
       volume = {467},
       number = {1},
        pages = {L21-L25},
          doi = {10.1093/mnrasl/slw257},
archivePrefix = {arXiv},
       eprint = {1611.00761},
 primaryClass = {astro-ph.GA},
       adsurl = {https://scixplorer.org/abs/2017MNRAS.467L..21H}
}

@ARTICLE{nibauer2026,
       author = {{Nibauer}, Jacob and {Chandra}, Vedant},
        title = "{Phase-Space Shells from the Milky Way's Last Major Merger}",
      journal = {arXiv e-prints},
         year = 2026,
        month = dec,
          eid = {arXiv:2612.17249},
        pages = {arXiv:2612.17249},
          doi = {10.48550/arXiv.2612.17249},
archivePrefix = {arXiv},
       eprint = {2612.17249},
 primaryClass = {astro-ph.GA},
       adsurl = {https://scixplorer.org/abs/2026arXiv261217249N}
}

@article{sobol1967,
  title={On the distribution of points in a cube and the approximate evaluation of integrals},
  author={Ilya M. Sobol},
  journal={USSR Computational Mathematics and Mathematical Physics},
  year={1967},
  volume={7},
  pages={86-112},
  url={https://api.semanticscholar.org/CorpusID:122581245}
}




\appendix

\section{DR4 fit posteriors}\label{section:corner}
\begin{figure*}
  \centering
  \includegraphics[width=\textwidth]{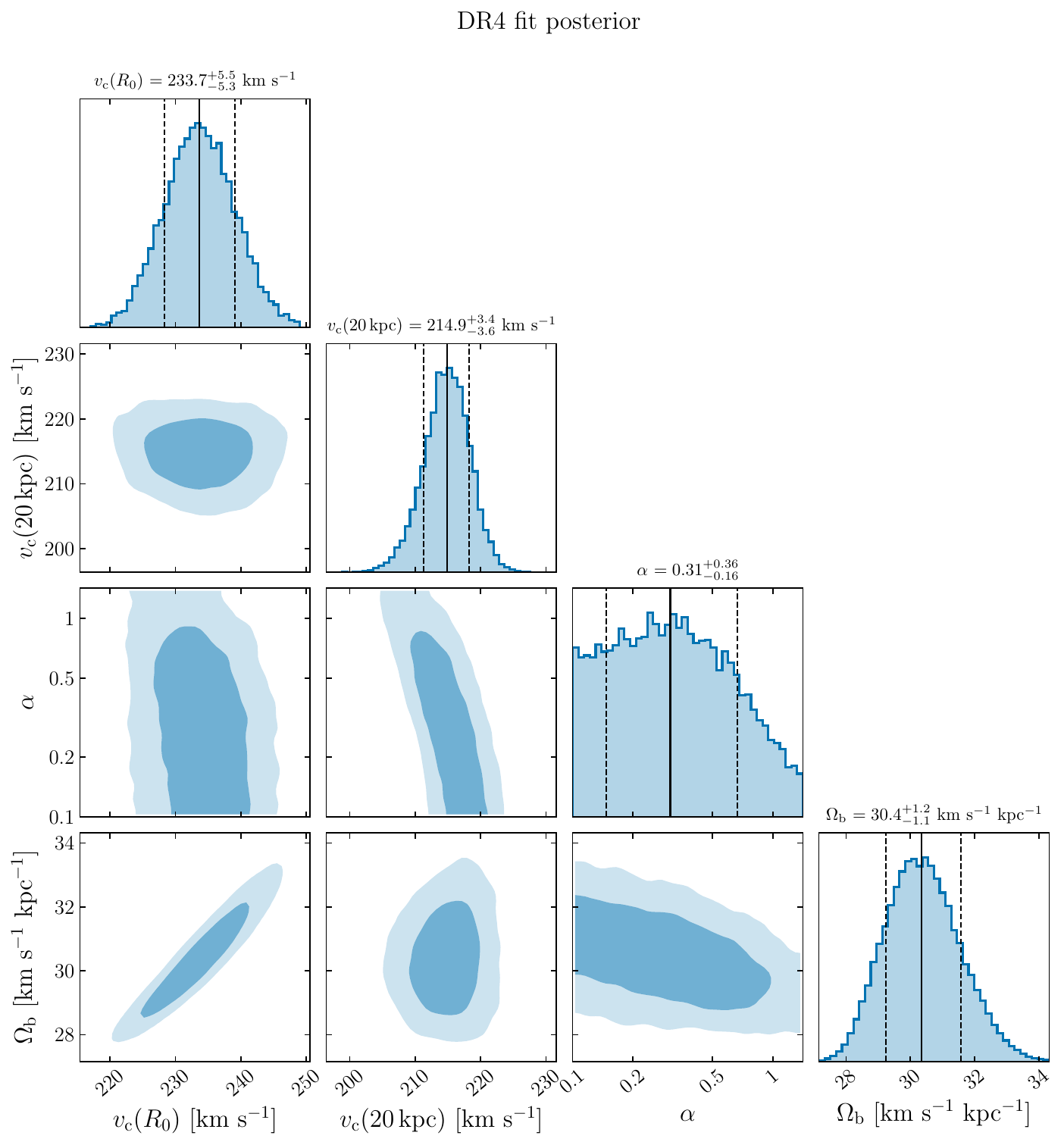}
  \caption{Posteriors of the fit of the potential and pattern speed to DR4 data. The medians and 16th--84th percentile ranges are marked and quoted above the diagonal panels. All parameters are well-constrained apart from the Einasto shape parameter $\alpha$, while the constraint on $v_\mathrm{c}(R_0)$ relies heavily on its prior.}
   \label{fig:dr4_corner}
\end{figure*}

We show the posteriors from the fit to the DR4 data in Fig.~\ref{fig:dr4_corner}. Most parameters are well-constrained, with the exception of the Einasto halo shape parameter $\alpha$. The constraint on $v_\mathrm{c}(R_0)$ is also reliant on its prior of $(234\pm6)\,\mathrm{km}\,\mathrm{s}^{-1}$, over which the posterior does not significantly improve.


\bsp	
\label{lastpage}
\end{document}